\documentclass[11pt]{article}
\usepackage{amssymb}
\usepackage{colortbl}
\usepackage{amsfonts,amsmath, longtable}
\usepackage{bm}
\usepackage{ulem}
\usepackage{comment}

\usepackage{hyperref}

        \def\theequation{\thesection.\arabic{equation}}

\newcommand{\tr}{{\rm tr}}
\newcommand{\ti}[1]{\tilde{#1}}

\newcommand{\mL}{{\mathcal L}}
\newcommand{\mM}{{\mathcal M}}
\newcommand{\mF}{{\mathcal F}}

\newcommand{\mH}{{\mathcal H}}

\newcommand{\mV}{{\mathcal V}}

\newcommand{\vf}{\varphi}
\newcommand{\al}{\alpha}
\newcommand{\be}{\beta}

\newcommand{\om}{\omega}
\newcommand{\vth}{\vartheta}
\newcommand{\de}{\delta}
\newcommand{\bnu}{{\bm{\nu}}}

\newcommand{\Mat}{ {\rm Mat}(N,\mathbb C) }

\newcommand{\mC}{\mathbb C}
\newcommand{\mZ}{\mathbb Z}

\newcommand{\ox}{\otimes}

\newcommand{\h}{\hbar}

\newcommand{\Om}{\Omega}

\newtheorem{theorem}{Theorem}[section]
\newtheorem{proposition}{Proposition}[section]

\newtheorem{lemma}{Lemma}[section]

\newenvironment{proof}{\par\noindent{\bf Proof.}}{\hfill$\scriptstyle\blacksquare$}
\def\beq{\begin{equation}}
\def\eq{\end{equation}}
\def\p{\partial}

\newcommand{\mat}[4]{\left(\begin{array}{cc}{#1}&{#2}\\ \ \\{#3}&{#4}
\end{array}\right)}

\begin{document}

\begin{center}

\setcounter{page}{1}

\vspace{0mm}

%\vspace{3mm}

{\Large{\bf
Boundary elliptic Knizhnik-Zamolodchikov equations and
}}

\vspace{3mm}

{\Large{\bf
quantum models of interacting tops
}}

\vspace{3mm}

{\Large{\bf from
associative Yang-Baxter equations of ${\rm BC}_n$ type
}}

%{\Large{\bf
%R-matrix-valued Lax pairs for higher Painlev\'e equations and
%}}

% \vspace{3mm}

%{\Large{\bf and its multispin generalizations}}

 \vspace{15mm}

 {\Large {M. Matushko}}$\,^{\diamond}$
\quad
 {\Large {A. Mostovskii}}$\,^{\diamond}$$\,^{*}$
\quad
 {\Large {A. Zotov}}$\,^{\diamond}$$\,^{*}$

  \vspace{10mm}

$\diamond$ --
 {\it Steklov Mathematical Institute of the Russian
Academy of Sciences,\\ 8 Gubkina St., Moscow, 119991, Russia}

%$\bullet$ --
%{\it Center for Advanced Studies, Skoltech, 143026, Moscow, Russia}

$*$ --
%{\it Institute for Theoretical and Mathematical Physics,\\ Lomonosov Moscow State University, 119991,  Moscow, Russia}
{\it Institute for Theoretical and Mathematical Physics,\\
Lomonosov Moscow State University, Moscow, 119991, Russia}

%$\flat$ -- {\it National Research Centre ''Kurchatov Institute'',\\
%Academician Kurchatov square, 1, Moscow, 123182, Russia}

   \vspace{5mm}

 {\small\rm {E-mails: matushko@mi-ras.ru, mostovskii.am21@physics.msu.ru, zotov@mi-ras.ru}}

\end{center}

\vspace{0mm}

\begin{abstract}
We describe the elliptic ${\rm gl}_N$ boundary Knizhnik-Zamolodchikov (KZ) equations
using the non-dynamical elliptic Belavin--Drinfeld $r$-matrix and a transformed Komori--Hikami $K$-matrix.
Our construction is based on the associative Yang-Baxter equations of type ${\rm BC}_n$.
We then consider a quantum version of the ${\rm BC}_n$-type model of interacting tops. We show that,
after scalar normalization, every solution of the boundary KZ connection satisfies
the non-stationary Schr\"odinger equation for this model.
As a by-product, we extend the $R$-matrix-valued Lax pair for the Calogero-Inozemtsev system to the quantum
and non-autonomous cases. The latter describes the $n$-particle extension of Painlev\'e VI. It is also
explained how the classical reflection equations follow from the associative Yang-Baxter equations of type ${\rm BC}_n$.
\end{abstract}

\bigskip
{\small{ \tableofcontents }}
\bigskip

%%%%%%%%%%%%%%%%%%%%%%%%%%%%%%%%%%%%%%%%%%%%%%%%%%%%%%%%%%%%%%%%%%%%%%%%%%%%%%%%%%%%%%%%%%%%%%%%%
%%%%%%%%%%%%%%%%%%%%%%%%%%%%%%%%%%%%%%%%%%%%%%%%%%%%%%%%%%%%%%%%%%%%%%%%%%%%%%%%%%%%%%%%%%%%%%%%%
\section{Introduction}\label{sec1}
\setcounter{equation}{0}

In the elliptic Calogero-Moser model the same quantum $R$-matrix
enters two constructions. Its derivative gives the spin interaction
in an $R$-matrix-valued Lax pair, while the first two regular terms of
its expansion give the spatial and modular components of the elliptic
Knizhnik-Zamolodchikov (KZ) connection \cite{LOZ14,GrZ18,GSZ}.
In this paper we study how this relation changes in the presence of a reflecting
boundary. We first recall the construction for the root system $A_{n-1}$,
and then extend it to type $\mathrm{BC}_n$.
%
%The equation in the modular parameter $\tau$ requires an
%identity involving the next coefficient of the boundary $K$-matrix.
%The same expansion determines the one-particle terms in the
%Schr\"odinger equation.

\paragraph{Interacting tops.}
The classical model of interacting tops was first derived from
 a matrix model \cite{Polych} and later described as a Hitchin system \cite{ZL}.
We use the formulation of \cite{GSZ}.
 The Hamiltonian of $n$ interacting ${\rm gl}_N$ tops is of the form
 \beq\label{q101}
 \begin{array}{c}
 \displaystyle{
 \mH^{\hbox{\tiny{A-tops}}}=\frac{1}{2}\sum\limits_{i=1}^n p_i^2
 +\sum\limits_{i=1}^n H^{\hbox{\tiny{top}}}(S^{i})
 +\frac{1}{2}\sum\limits_{i,j:\,i\neq j}^n
 \mV(S^{i},S^{j},q_i-q_j)\,.
 }
 \end{array}
 \eq
Here $S^i\in\Mat$ is the spin matrix of the $i$-th top. We use the
rank-one orbits with $\tr S^i=g$ and the convention $\{p_i,q_j\}=\delta_{ij}$.
The interaction of two tops is given by
 \beq\label{q102}
 \begin{array}{c}
 \displaystyle{
 \mV(S^{i},S^{j},q_i-q_j)=
 \tr_{12}\Big(\p_{q_i}r_{12}(q_{i}-q_j)\,S^{i}_1 S^{j}_2\Big)\,,\qquad r_{12}\in{\rm Mat}_N^{\otimes 2}\,,
 }
 \end{array}
 \eq
where $S_1=S\otimes 1_N$ and $S_2=1_N\otimes S$. The classical $r$-matrix
is the first non-trivial term in the quasi-classical expansion of a quantum $R$-matrix
 \beq\label{q103}
  \begin{array}{c}
      \displaystyle{
R^\hbar_{12}(q)=\frac{1}{\hbar}\,1_N\otimes 1_N+r_{12}(q)+\hbar\,m_{12}(q)+O(\hbar^2)\in{\rm Mat}_N^{\otimes 2}\,.
 }
  \end{array}
  \eq
We assume that $R$ satisfies the associative Yang-Baxter equation
 (AYBE) \cite{FK,Pol}
 \beq\label{q104}
 \begin{array}{c}
 \displaystyle{
 R^\hbar_{12}(q_{1}-q_2)
 R^{\eta}_{23}(q_{2}-q_3)=R^{\eta}_{13}(q_{1}-q_3)R_{12}^{\hbar-\eta}(q_{1}-q_2)+
 R^{\eta-\hbar}_{23}(q_{2}-q_3)R^\hbar_{13}(q_{1}-q_3)
 }
 \end{array}
 \eq
and certain additional properties (namely, skew-symmetry and unitarity conditions).
 The same expansion determines the Hamiltonian
of an individual top \cite{LOZ161,GSZ}:
 \beq\label{q105}
  \begin{array}{c}
     \displaystyle{
 H^{\hbox{\tiny{top}}}(S)=\frac{1}{2}\,\tr_{12}\Big(m_{12}(0)S_1S_2\Big)
 \,,\qquad S\in\Mat\,.
 %\,,\qquad
 %S_1=S\otimes 1_N\,.
 }
  \end{array}
  \eq
For $n=1$ the centre of mass moves freely and the spin evolves according
to (\ref{q105}). For $N=1$ we have $S^i=g$ and (\ref{q101}) reduces,
up to an additive constant at fixed $\tau$, to the elliptic
Calogero-Moser Hamiltonian \cite{Ca,OP}
 \beq\label{q106}
  \begin{array}{c}
  \displaystyle{
H^{\hbox{\tiny{CM}}}=\sum\limits_{i=1}^n\frac{p_i^2}{2}-g^2\sum\limits_{i>j}^n\wp(q_i-q_j)\,.
 }
 \end{array}
 \eq
%
%Indeed, by (\ref{q505}) the omitted term is $n^2g^2c_\tau/2$.

\paragraph{$R$-matrix-valued Lax pairs and quantum interacting tops.}
The Lax pair for (\ref{q106}) constructed in \cite{LOZ14} consists of
$n\times n$ matrices with entries in $\mathrm{Mat}_N^{\ox n}$,
 \beq\label{q107}
 \begin{array}{c}
 \displaystyle{
 \mL_{ij}(z)=\de_{ij}p_i+g(1-\de_{ij})R^z_{ij}(q_{ij})\in{\rm Mat}_N^{\ox n}\,,\qquad q_{ij}=q_i-q_j\,,
 }
 \\ \ \\
 \displaystyle{
 \mM_{ij}(z)=g(1-\de_{ij})F^z_{ij}(q_{ij})
 -g\de_{ij}\sum\limits_{k\neq i}F^0_{ik}(q_{ik})+g\de_{ij}\mF^0\,,
 }
 \end{array}
 \eq
where
 \beq\label{q108}
 \begin{array}{c}
 \displaystyle{
 F^z_{ij}(q)=\p_q R^z_{ij}(q)\,,\qquad
 F^0_{ij}(q)=\p_q r_{ij}(q)\,,\qquad
 \mF^0=\sum\limits_{i<j}F^0_{ij}(q_{ij})\,.
 }
 \end{array}
 \eq
We use the elliptic Baxter-Belavin $R$-matrix
\cite{BB,Belavin} in the form of \cite{LOZ15}, see (\ref{q717}).
The operator $R^z_{ij}$ acts in the $i$-th and $j$-th factors of
$(\mC^N)^{\ox n}$.
The parameter denoted by $\hbar$ in (\ref{q103}) now plays the role of
the spectral parameter $z$. The Planck constant in the differential
operators below is independent of $z$. For $N=1$ the pair reduces to
Krichever's pair \cite{Krich1} up to a scalar term in $\mM$.

The classical Lax equation
 \beq\label{q109}
 \begin{array}{c}
 \displaystyle{
\dot{\mL}(z)\equiv\{H^{\hbox{\tiny{CM}}},{\mL}(z)\} =[\mL(z),\mM(z)]
 }
 \end{array}
 \eq
reproduces the equations of motion
 \beq\label{q110}
 \begin{array}{c}
 \displaystyle{
 \dot q_i=p_i\,,\qquad
 \dot p_i=g^2\sum\limits_{j\neq i}\wp'(q_{ij})\,,\qquad i=1,\ldots,n\,.
 }
 \end{array}
 \eq
Separating the last term of $\mM$ in (\ref{q107}) we obtain the
half-quantum Lax equation \cite{GrZ18,GSZ}:
 \beq\label{q111}
 \begin{array}{c}
 \displaystyle{
[g\,1_n\otimes\mF^0,\mL(z)]+\{H^{\hbox{\tiny{CM}}},{\mL}(z)\} =[\mL(z),\mM(z)-g\,1_n\otimes\mF^0]\,.
 }
 \end{array}
 \eq
The term $g\,1_n\ox\mF^0$ is scalar in the auxiliary space.
To explain its meaning, consider the pair potential (\ref{q102}).
 Quantization of the spin variables in the fundamental representation
 amounts to replacing the spin matrix $S^{i}$ of the $i$-th top by the permutation operator. Then
 \beq\label{q112}
 \begin{array}{c}
 \displaystyle{
 \mV(S^{i},S^{j},q_i-q_j)
 \quad\longrightarrow\quad
 \tr_{ab}\Big(F^0_{ab}(q_{ij})P_{ai}P_{bj}\Big)=F^0_{ij}(q_{i}-q_j)\,,
 }
 \end{array}
 \eq
where the trace is taken over the two copies $a,b$ of ${\rm Mat}_N$.
 Thus, $\mF^0$ is the sum of the pair interactions of the quantum tops
in the fundamental
representation.

Replacing $p_i$ by $\hat p_i=-\imath\h\p_i$, $\p_i=\p/\p q_i$, in
(\ref{q107}) gives the quantum Lax matrix $\hat{\mL}(z)$.
The quantum Lax equation reads \cite{GrZ18}
 \beq\label{q113}
 \begin{array}{c}
 \displaystyle{
 [{\hat H}^{\hbox{\tiny{CM}}},\hat{\mL}(z)]=-\imath\h[\hat{\mL}(z),\mM(z)]\,,\qquad
 {\hat H}^{\hbox{\tiny{CM}}}=\frac12\sum\limits_{i=1}^n\hat p_i^2-g^2\sum\limits_{i<j}\wp(q_{ij})\,.
 }
 \end{array}
 \eq
Moving the commutator with $g\,1_n\ox\mF^0$ to the left hand side
gives the Lax equation for the quantum tops
 \beq\label{q114}
 \begin{array}{c}
 \displaystyle{
 [\hat\mH^{\hbox{\tiny{A-tops}}},\hat{\mL}(z)]
 =-\imath\h[\hat{\mL}(z),\mM(z)-g\,1_n\ox\mF^0]\,,
 }
 \\ \ \\
 \displaystyle{
 \hat\mH^{\hbox{\tiny{A-tops}}}={\hat H}^{\hbox{\tiny{CM}}}\,{\rm Id}-\imath\h g\,\mF^0\,.
 }
 \end{array}
 \eq
For this $A$-type model, commuting quantum Hamiltonians can be obtained by taking
the differential limit of the commuting difference operators described in \cite{MZ}.
They were also constructed in \cite{ChM} using $R$-matrix Dunkl operators.

\paragraph{KZ equations and the non-stationary Schr\"odinger equation.}
Identify $q_i$ with the marked points on the elliptic curve of modulus
$\tau$. Elliptic analogues of the Knizhnik-Zamolodchikov (KZ) equations \cite{KZ} with non-dynamical
elliptic Belavin-Drinfeld $r$-matrices \cite{BD} were studied in \cite{Etingof,KT,TaKZ}.
For the corresponding quantization of isomonodromic deformations on the torus see
\cite{Korot}. Below we follow the formulation of \cite{LOZ14}.
The elliptic KZ equations for a function $\psi$ with values in $(\mC^N)^{\ox n}$ are
 \beq\label{q115}
 \begin{array}{c}
 \displaystyle{
 \nabla_i\psi=0\,,\qquad
 \nabla_i=\h\p_{q_i}+\nu\sum\limits_{j\neq i}r_{ij}(q_{i}-q_j)\,,\qquad i=1,\ldots,n\,,
 }
 \\ \ \\
 \displaystyle{
 \nabla_\tau\psi=0\,,\qquad
 \nabla_\tau=\frac{2\pi\imath}{N}\h\p_\tau+\nu\sum\limits_{i<j}m_{ij}(q_{i}-q_j)\,,
 \qquad \psi\in(\mC^N)^{\ox n}\,.
 }
 \end{array}
 \eq
The classical Yang-Baxter equation for $r_{ij}$ (see (\ref{q226})) and
certain identities for $m$-matrices (see (\ref{q225}), (\ref{q229}), (\ref{q325})) coming from AYBE (\ref{q104}),
 imply the flatness conditions
 \beq\label{q116}
 \begin{array}{c}
 \displaystyle{
 [\nabla_i,\nabla_j]=0\,,\qquad [\nabla_i,\nabla_\tau]=0\,.
 }
 \end{array}
 \eq
By \cite{LOZ14}, any solution of (\ref{q115}) satisfies
 \beq\label{q117}
 \begin{array}{c}
 \displaystyle{
 \frac{2\pi\imath n}{N}\,\h\nu\p_\tau\psi
 =\Big(-\frac{\h^2}{2}\sum\limits_{i=1}^n\p_i^2
 +\nu^2\sum\limits_{i<j}\wp(q_{ij})-\h\nu\mF^0\Big)\psi
 =\left.\hat\mH^{\hbox{\tiny{A-tops}}}\right|_{g=-\imath\nu}\psi\,.
 }
 \end{array}
 \eq

\paragraph{Purpose of the paper.} We extend this construction to type $\mathrm{BC}_n$.
For $\mathrm{BC}_n$ we start with the scalar Hamiltonian
of the Calogero-Inozemtsev model \cite{Inoz89}
 \beq\label{q118}
 \begin{array}{c}
 \displaystyle{
 H^{\hbox{\tiny{CI}}}=\frac12\sum_{i=1}^n p_i^2
 -g^2\sum_{i<j}^n\Big(\wp(q_i-q_j)+\wp(q_i+q_j)\Big)
 -\frac12\sum_{i=1}^n\sum_{a=0}^3\bar\nu_a^2\wp(q_i+\Om_a)\,,
 }
 \end{array}
 \eq
where $\Om_0=0$, $\Om_1=1/2$, $\Om_2=(1+\tau)/2$, $\Om_3=\tau/2$.
The five coupling constants $g,\bar\nu_0,\bar\nu_1,\bar\nu_2,\bar\nu_3$
are independent. The $2n\times 2n$ Lax pair of Takasaki \cite{Ta}
was extended to an $R$-matrix-valued pair in \cite{MMZ,MMZ2}.
In addition to $R^z_{ij}(q_i-q_j)$ it contains $\tilde R^z_{ij}(q_i+q_j)$
and a boundary matrix $\tilde K_i^z(q_i)$.
 The ${\rm BC}_n$ analogue of AYBEs (\ref{q104})
  was described in \cite{MMZ} by extending Kirillov's $B$-type algebra \cite{Kir}. Their
elliptic matrix representation \cite{MMZ2} uses a transformation
of the Komori-Hikami $K$-matrix \cite{KH2}. The classical interacting tops
and the quantization of their spin variables were studied in \cite{DZ}.
For the scalar quantum Calogero-Inozemtsev system a $2n\times 2n$ Lax pair
was obtained from elliptic Dunkl operators in \cite{Ch}.

Boundary Gaudin Hamiltonians and the corresponding KZ equations go back
to \cite{Hikami2}.  Here we work with a
non-dynamical vertex $r$-matrix. Elliptic boundary systems include the dynamical
$\mathfrak{sl}_2$ construction of \cite{GZZ} and the open $Z_N$
Gaudin model of \cite{YSZ}.
% For related constructions see the universal
%KZB connection for reduced root systems \cite{TLY} and the folding
%of dynamical $r$-matrices in \cite{Stokman}.
 Our aim is to determine a compatible
$\tau$-equation for the boundary system and to derive non-stationary
Schr\"odinger equation similarly to (\ref{q117}).

%\paragraph{Main results.}
Write $r_{ij},r^+_{ij},k_i$ for the constant terms of $R^z_{ij}$,
$\tilde R^z_{ij},\tilde K^z_i$ at $z=0$ and $m_{ij},m^+_{ij},l_i$ for the
coefficients of $z$. The residue of $\tilde K^z_i$ is
$\bnu\,1_N/2$, where $\bnu=\nu_0+\nu_1+(-1)^N\nu_2+\nu_3$.
The coupling constant $\nu$ is independent of the four parameters $\nu_a$.
The components of the boundary elliptic KZ connection are
 \beq\label{q119}
 \begin{array}{c}
 \displaystyle{
 \nabla_i=\h\p_{z_i}+\nu\sum\limits_{j\neq i}(r_{ij}+r^+_{ij})+\bnu k_i\,,
 \qquad
 \nabla_\tau=\frac{2\pi\imath}{N}\h\p_\tau+
 \nu\sum\limits_{i<j}(m_{ij}+m^+_{ij})+\frac{\bnu}{2}\sum\limits_i l_i\,.
 }
 \end{array}
 \eq
We prove flatness in Section~\ref{sec4}. In particular, the cancellation
in $[\nabla_i,\nabla_\tau]$ uses the quadratic classical reflection
equation.
Necessary identities are derived from ${\rm BC}_n$ AYBEs.

For $q_i=z_i$ and $\h\kappa\neq0$, a common solution $\psi$ of the KZ equations, after the scalar
normalization (see (\ref{q614})), satisfies
 \beq\label{q120}
 \begin{array}{c}
 \displaystyle{
 \imath\h \kappa\p_\tau\Psi=\hat\mH^{\hbox{\tiny{BC-tops}}}(g|\mu)\Psi\,,
 }
 \\ \ \\
  \displaystyle{
 \kappa=\frac{2\pi}{N}\Big(2\nu(n-1)+\bnu^2\Big)\,,\quad
 g=-\imath\nu\,,\quad \mu_a=-\imath\bnu\nu_a\,.
 }
 \end{array}
 \eq
%
%provided $\kappa\h\neq0$. The unnormalized identity (\ref{q602}) also holds
%for $\kappa=0$. The Hamiltonian (\ref{q516}) is obtained independently from
%the quantum Lax equation. For $\nu\neq0$ its spin interaction agrees
%with that of the direct quantization in \cite{DZ} after the parameter
%change (\ref{q613}) and multiplication by $-\h\nu$. The scalar
%potentials are in general different. We also give a normalization
%(\ref{q615}) which allows arbitrary boundary parameters $\mu_a$.
%The coefficient $\kappa$ is then determined by (\ref{q616}).

%\paragraph{Organization of the paper.}
The paper is organized as follows.
Section~\ref{sec2} derives the reflection identities.
Section~\ref{sec3} treats the classical and quantum Lax pairs and their
non-autonomous versions. Section~\ref{sec4} proves flatness of
(\ref{q119}). Section~\ref{sec5} compares the two Hamiltonians of
interacting tops. Section~\ref{sec6} derives (\ref{q120}).% and describes the exceptional parameter values.
The Appendix gives our conventions
for elliptic functions and the explicit $R$- and $K$-matrices.

%%%%%%%%%%%%%%%%%%%%%%%%%%%%%%%%%%%%%%%%%%%%%%%%%%%%%%%%%%%%%%%%%%%%%%%%%%%%%%%%%%%%%%%%%%%%%%%%%
%%%%%%%%%%%%%%%%%%%%%%%%%%%%%%%%%%%%%%%%%%%%%%%%%%%%%%%%%%%%%%%%%%%%%%%%%%%%%%%%%%%%%%%%%%%%%%%%%
\section{\texorpdfstring{${\rm BC}_n$}{BCn} associative Yang-Baxter equations}\label{sec2}
\setcounter{equation}{0}

\subsection{General form}
Following \cite{MMZ}, consider the associative algebra with generators
 \beq\label{q201}
 \begin{array}{c}
 \displaystyle{
 R^z_{ij}=R^z_{ij}(q_{ij})\,,\qquad
 \tilde R^z_{ij}=\tilde R^z_{ij}(q_{ij}^+)\,,\qquad
 \tilde K^z_i=\tilde K^z_i(q_i)\,,\qquad
 q_{ij}=q_i-q_j\,,\quad q_{ij}^+=q_i+q_j\,,
 }
 \end{array}
 \eq
where $i,j=1,\ldots,n$, $i\neq j$. In a matrix representation the first two
generators act in the $i$-th and $j$-th tensor components of $(\mC^N)^{\ox n}$,
while $\tilde K^z_i$ acts in the $i$-th component only.
%All identities are understood as meromorphic identities in the parameters.
%Distinct index letters in (\ref{q202})--(\ref{q208}) refer to distinct sites.

\paragraph{Commutation relations.}
Generators with disjoint sets of indices commute
 \beq\label{q202}
 \begin{array}{c}
 \displaystyle{
 [\tilde K_i^z,\tilde K_j^w]=0\,,\qquad
 [\tilde K_i^z,R_{jk}^w]=0\,,\qquad
 [\tilde K_i^z,\tilde R_{jk}^w]=0\,,
 }
 \end{array}
 \eq
 \beq\label{q203}
 \begin{array}{c}
 \displaystyle{
 [R_{ij}^z,R_{kl}^w]=0\,,\qquad
 [R_{ij}^z,\tilde R_{kl}^w]=0\,,\qquad
 [\tilde R_{ij}^z,\tilde R_{kl}^w]=0\,.
 }
 \end{array}
 \eq
\paragraph{Three-term relations.}
Besides the associative Yang-Baxter equation (\ref{q104})
 \beq\label{q204}
 \begin{array}{c}
 \displaystyle{
 R^z_{ij}R^w_{jk}=R^w_{ik}R^{z-w}_{ij}+R^{w-z}_{jk}R^z_{ik}
 }
 \end{array}
 \eq
we have three mixed relations
 \beq\label{q205}
 \begin{array}{c}
 \displaystyle{
 R^z_{ij}\tilde R^w_{jk}
 =\tilde R^w_{ik}R^{z-w}_{ij}+\tilde R^{w-z}_{jk}\tilde R^z_{ik}\,,
 }
 \end{array}
 \eq
 \beq\label{q206}
 \begin{array}{c}
 \displaystyle{
 R^z_{jk}\tilde R^w_{ik}
 =\tilde R^w_{ij}R^{z-w}_{jk}+\tilde R^{w-z}_{ik}\tilde R^z_{ij}\,,
 }
 \end{array}
 \eq
 \beq\label{q207}
 \begin{array}{c}
 \displaystyle{
 \tilde R^z_{jk}R^w_{ik}
 =\tilde R^w_{ij}\tilde R^{z-w}_{jk}+R^{w-z}_{ik}\tilde R^z_{ij}\,.
 }
 \end{array}
 \eq
\paragraph{Four-term relation.}
The relation involving the boundary generators is of the form
 \beq\label{q208}
 \begin{array}{c}
 \displaystyle{
 R_{ij}^{w+z}\tilde K_j^w
 =\tilde K_i^w R_{ij}^{z-w}
 +\tilde R_{ij}^{w-z}\tilde K_i^z
 +\tilde K_j^{-z}\tilde R_{ij}^{w+z}\,.
 }
 \end{array}
 \eq
%
%For $i=1$, $j=2$ the arguments of all matrices in (\ref{q208}) are displayed in (\ref{q215}).
%
We now specialize to the elliptic representation of \cite{MMZ2}.
In addition to the defining relations, it has the symmetry properties
 \beq\label{q209}
 \begin{array}{c}
 \displaystyle{
 R^z_{ij}(x)=-R^{-z}_{ji}(-x)\,,\qquad
 \tilde R^z_{ij}(x)=\tilde R^z_{ji}(x)
 }
 \end{array}
 \eq
and the unitarity relations
 \beq\label{q210}
 \begin{array}{c}
 \displaystyle{
 R^z_{ij}R^z_{ji}=\Big(\wp(z)-\wp(q_{ij})\Big){\rm Id}\,,\qquad
 \tilde R^z_{ij}\tilde R^{-z}_{ji}=\Big(\wp(q_{ij}^+)-\wp(z)\Big){\rm Id}\,,
 }
 \end{array}
 \eq
 \beq\label{q211}
 \begin{array}{c}
 \displaystyle{
 \tilde K_i^z\tilde K_i^{-z}=
 \sum\limits_{a=0}^3\Big(\bar\nu_a^2\wp(q_i+\Om_a)
 -\bar{\nu'}_a^{\,2}\wp(z+\Om_a)\Big){\rm Id}\,.
 }
 \end{array}
 \eq
Here the constants $\bar\nu_a$ and $\bar{\nu'}_a$ are obtained by applying
(\ref{q709}) to $\nu_a$ and $\nu'_a$, respectively.
The signs relating $\nu'_a$ to $\nu_a$ are given in (\ref{q710}).

\subsection{\texorpdfstring{$R$}{R}- and \texorpdfstring{$K$}{K}-matrix identities}

\paragraph{Quantum $R$- and $K$-matrices.}
In the elliptic representation the generators (\ref{q201}) are meromorphic
functions of two variables. The matrices $R^\hbar_{12}(z)$, $\tilde R^\hbar_{12}(z)$
and $\tilde K^\hbar(z)$ are given explicitly in (\ref{q717})--(\ref{q719})
in the Appendix.
Besides the skew-symmetry and unitarity properties (\ref{q209})--(\ref{q211}),
we use the quantum Yang-Baxter equation
 \beq\label{q212}
 \begin{array}{c}
 \displaystyle{
 R^{\hbar}_{12}(x_1-x_2)  R^{\hbar}_{13}(x_1-x_3) R^{\hbar}_{23}(x_2-x_3) =
 R^{\hbar}_{23}(x_2-x_3)  R^{\hbar}_{13}(x_1-x_3)  R^{\hbar}_{12}(x_1-x_2)\,,
 }
 \end{array}
 \eq
the cubic identity \cite{LOZ14,Z15}
 \beq\label{q213}
 \begin{array}{c}
 \displaystyle{
 R_{12}^\hbar R_{23}^\hbar R_{31}^\hbar + R_{13}^\hbar R_{32}^\hbar R_{21}^\hbar = - \wp'(\hbar){\rm Id}\,,
 }
 \end{array}
 \eq
where $R^\hbar_{ij}=R^\hbar_{ij}(x_i-x_j)$, and the quantum reflection equation \cite{Skl-refl,MMZ2}
 \beq\label{q214}
 \begin{array}{c}
 \displaystyle{
 R_{12}^{\hbar}(u-v)\tilde{K}_1^\hbar(u)\tilde{R}_{12}^{\hbar}(u+v)
 \tilde{K}_2^\hbar(v)=\tilde{K}_2^\hbar(v)\tilde{R}_{12}^{\hbar}(u+v)
 \tilde{K}_1^\hbar(u)R_{12}^{\hbar}(u-v)\,.
 }
 \end{array}
 \eq
The four-term relation (\ref{q208}) with all arguments displayed reads
 \beq\label{q215}
 \begin{array}{c}
 \displaystyle{
 R_{12}^{\rho+\mu}(z-w)\tilde{K}^\rho_2(w)=\tilde{K}^\rho_1(z)R_{12}^{\mu-\rho}(z-w)+
 \tilde{R}_{12}^{\rho-\mu}(z+w)\tilde{K}^\mu_1(z)+
 \tilde{K}_2^{-\mu}(w)\tilde{R}_{12}^{\rho+\mu}(z+w)\,.
 }
 \end{array}
 \eq

\paragraph{Classical $r$- and $k$-matrices.}
Consider the expansions at $\hbar=0$
 \beq\label{q216}
 \begin{array}{c}
 \displaystyle{
 R_{12}^\hbar(z)=\frac{1_N\otimes 1_N}{\hbar}+r_{12}(z)+\h\, m_{12}(z)+O(\hbar^2)\,,
 }
 \end{array}
 \eq
 \beq\label{q217}
 \begin{array}{c}
 \displaystyle{
 \tilde{R}_{12}^\hbar(z)=\frac{1_N\otimes 1_N}{\hbar}+\tilde{r}_{12}(z)+\h\, \tilde{m}_{12}(z)+O(\hbar^2)\,,
 }
 \end{array}
 \eq
 \beq\label{q218}
 \begin{array}{c}
 \displaystyle{
 \tilde{K}^{\hbar}(z) = \frac{\bnu}{2\hbar}1_N+k(z)+\h\, l(z)+O(\hbar^2)\,.
 }
 \end{array}
 \eq
Here $\bnu=2\bar{\nu'}_0$ by (\ref{q720}).
The coefficients in (\ref{q216})--(\ref{q218}) are given explicitly
in (\ref{q721})--(\ref{q725}). We use the notation
 \beq\label{q219}
 \begin{array}{c}
 \displaystyle{
 r_{ij}=r_{ij}(z_i-z_j)\,,\qquad r^+_{ij}=\tilde r_{ij}(z_i+z_j)\,,\qquad k_i=k_i(z_i)\,,
 }
 \\ \ \\
 \displaystyle{
 m_{ij}=m_{ij}(z_i-z_j)\,,\qquad m^+_{ij}=\tilde m_{ij}(z_i+z_j)\,,\qquad l_i=l_i(z_i)\,.
 }
 \end{array}
 \eq
It follows from (\ref{q209}) that
 \beq\label{q220}
 \begin{array}{c}
 \displaystyle{
 r_{ij}=-r_{ji}\,,\qquad r^+_{ij}=r^+_{ji}\,,
 }
 \end{array}
 \eq
 \beq\label{q221}
 \begin{array}{c}
 \displaystyle{
 m_{ij}=m_{ji}\,,\qquad m^+_{ij}=m^+_{ji}\,.
 }
 \end{array}
 \eq
In addition, (\ref{q714}) implies
 \beq\label{q222}
 \begin{array}{c}
 \displaystyle{
 [R_{12}^\hbar(z),\tilde R_{12}^\eta(w)]=0\,,\qquad
 [r_{12},r^+_{12}]=[r_{12},m^+_{12}]=[m_{12},r^+_{12}]=0\,.
 }
 \end{array}
 \eq
Comparing the constant terms in the unitarity relations (\ref{q210}), (\ref{q211}), we get
 \beq\label{q223}
 \begin{array}{c}
 \displaystyle{
 r_{12}^2-2m_{12}=\wp(z_1-z_2)\,{\rm Id}\,,\qquad
 (r^+_{12})^2-2m^+_{12}=\wp(z_1+z_2)\,{\rm Id}\,,
 }
 \end{array}
 \eq
 \beq\label{q224}
 \begin{array}{c}
 \displaystyle{
 k^2(\xi)-\bnu\,l(\xi)=
 \Big(\sum\limits_{a=0}^3\bar\nu_a^2\wp(\xi+\Om_a)
 -\sum\limits_{a=1}^3\bar{\nu'}_a^{\,2}\wp(\Om_a)\Big){\rm Id}\,.
 }
 \end{array}
 \eq
The second sum starts at $a=1$ since $\wp(\hbar)=\hbar^{-2}+O(\hbar^2)$.
Commuting (\ref{q223}) with $r_{12}$ and $r^+_{12}$, respectively, and
using (\ref{q224}) for $k$ gives
 \beq\label{q225}
 \begin{array}{c}
 \displaystyle{
 [r_{12},m_{12}]=0\,,\qquad [r^+_{12},m^+_{12}]=0\,, \qquad [k,l]=0\,.
 }
 \end{array}
 \eq
%
%
%For the last equality in (\ref{q225}) this argument first gives
%$\bnu[k,l]=0$. Since $k$ and $l$ are linear in the four boundary
%parameters, $[k,l]=0$ holds also on the hyperplane $\bnu=0$ by
%polynomial continuation.

\paragraph{Classical Yang-Baxter equations.}
The term of order $\hbar^{-1}$ in (\ref{q212}) gives
 \beq\label{q226}
 \begin{array}{c}
 \displaystyle{
 [r_{ik},r_{kj}]+[r_{ij},r_{kj}]+[r_{ij},r_{ki}]=0\,.
 }
 \end{array}
 \eq
Let $\rho_j$ be the involution acting on matrix-valued functions by
 \beq\label{q227}
 \begin{array}{c}
 \displaystyle{
 (\rho_j A_{ij})(z_i,z_j)=J_jA_{ij}(z_i,-z_j)J_j\,,
 }
 \end{array}
 \eq
where $J$ is defined in (\ref{q715}). In particular,
$\rho_j r_{ij}=r^+_{ij}$, $\rho_i r_{ij}=-r^+_{ij}$ and
$\rho_j m_{ij}=\rho_i m_{ij}=m^+_{ij}$ by (\ref{q716})--(\ref{q718}).
Applying $\rho_i$, $\rho_j$ and $\rho_k$
to (\ref{q226}) and using (\ref{q220}) we obtain, respectively,
 \beq\label{q228}
 \begin{array}{c}
 \displaystyle{
 [r^+_{ik},r_{kj}]+[r^+_{ij},r_{kj}]+[r^+_{ij},r^+_{ki}]=0\,,
 }
 \\ \ \\
 \displaystyle{
 [r_{ik},r^+_{kj}]+[r^+_{ij},r^+_{kj}]+[r^+_{ij},r_{ki}]=0\,,
 }
 \\ \ \\
 \displaystyle{
 [r^+_{ik},r^+_{kj}]+[r_{ij},r^+_{kj}]+[r_{ij},r^+_{ki}]=0\,.
 }
 \end{array}
 \eq
\begin{proposition}
The coefficients of (\ref{q216}) satisfy the identities
{\rm \cite{LOZ14}}
 \beq\label{q229}
 \begin{array}{c}
 \displaystyle{
 [r_{ij},m_{ik}+m_{jk}]+[r_{ik}, m_{ij}+m_{jk}]=0\,,
 }
 \end{array}
 \eq
 \beq\label{q230}
 \begin{array}{c}
 \displaystyle{
 [r_{ij}, r_{jk}]_+ + [r_{jk},r_{ki}]_+ + [r_{ij},r_{ki}]_{+} + 2(m_{ij} + m_{jk} + m_{ik}) = 0\,.
 }
 \end{array}
 \eq
\end{proposition}
Here $[A,B]_+=AB+BA$.
\begin{proof}
The coefficient of $\hbar^{-1}$ in (\ref{q213}) gives (\ref{q230}).
By (\ref{q220}), (\ref{q223}) and (\ref{q230}) the matrix
$(r_{ij}+r_{jk}+r_{ki})^2$ is scalar.
Since (\ref{q226}) gives $[r_{ij}+r_{ik},r_{jk}]=-[r_{ij},r_{ik}]$,
we have
$[r_{ij}+r_{ik},r_{ij}+r_{jk}+r_{ki}]=-3[r_{ij},r_{ik}]$.
Taking the commutator of $r_{ij}+r_{ik}$ with
$(r_{ij}+r_{jk}+r_{ki})^2$ we thus obtain
$[[r_{ij},r_{ik}],r_{ij}+r_{jk}+r_{ki}]_+=0$.
By (\ref{q223}) and (\ref{q226}) twice the left hand side of
(\ref{q229}) is equal to
 \begin{equation*}
 \begin{array}{c}
 \displaystyle{
 [r_{ij},r_{ik}^2]+[r_{ik},r_{ij}^2]+[r_{ij}+r_{ik},r_{jk}^2]
 =-[[r_{ij},r_{ik}],r_{ij}+r_{jk}+r_{ki}]_+=0\,.
 }
 \end{array}
 \end{equation*}
This proves (\ref{q229}).
\end{proof}

Applying the involutions (\ref{q227}) to (\ref{q229}) and
(\ref{q230}) and using (\ref{q220}), (\ref{q221}) we get
 \beq\label{q231}
 \begin{array}{c}
 \displaystyle{
 [r^+_{ij},m^+_{ik}+m_{jk}]+[r^+_{ik}, m^+_{ij}+m_{jk}]=0\,,
 }
 \\ \ \\
 \displaystyle{
 [r^+_{ij},m_{ik}+m^+_{jk}]+[r_{ik}, m^+_{ij}+m^+_{jk}]=0\,,
 }
 \\ \ \\
 \displaystyle{
 [r_{ij},m^+_{ik}+m^+_{jk}]+[r^+_{ik}, m_{ij}+m^+_{jk}]=0\,,
 }
 \end{array}
 \eq
 \beq\label{q232}
 \begin{array}{c}
 \displaystyle{
 -[r^+_{ij}, r_{jk}]_+ + [r_{jk},r^+_{ki}]_+ - [r^+_{ij},r^+_{ki}]_{+} + 2(m^+_{ij} + m_{jk} + m^+_{ik}) = 0\,,
 }
 \\ \ \\
 \displaystyle{
 -[r^+_{ij}, r^+_{jk}]_+ - [r^+_{jk},r_{ki}]_+ + [r^+_{ij},r_{ki}]_{+} + 2(m^+_{ij} + m^+_{jk} + m_{ik}) = 0\,,
 }
 \\ \ \\
 \displaystyle{
 [r_{ij}, r^+_{jk}]_+ - [r^+_{jk},r^+_{ki}]_+ - [r_{ij},r^+_{ki}]_{+} + 2(m_{ij} + m^+_{jk} + m^+_{ik}) = 0\,.
 }
 \end{array}
 \eq

\paragraph{Classical reflection equations.}
Substituting (\ref{q216})--(\ref{q218}) into (\ref{q214}) with $u=z_1$, $v=z_2$,
we first assume $\bnu\neq0$. Dividing the coefficient of $\hbar^{-2}$
by $\bnu/2$ and multiplying the coefficient of $\hbar^{-1}$ by $4$ gives
 \beq\label{q233}
 \begin{array}{c}
 \displaystyle{
 [ r_{12}, k_1+k_2 ]
 + [r^{+}_{12}, k_2-k_1]+\frac{\bnu}{2} [ r_{12}, \, r^{+}_{12}]=0\,,
 }
 \end{array}
 \eq
 \beq\label{q234}
 \begin{array}{c}
 \displaystyle{
 \begin{aligned}
 & 2\bnu \Bigl( [m_{12}, k_1 + k_2] + [r_{12}, l_1 + l_2]
 +[m^{+}_{12},k_2-k_1]  + [r^{+}_{12},l_2-l_1] \Bigr) \\
 &+ 2\bnu \Bigl( r_{12} k_1  r^{+}_{12} - r^{+}_{12} k_1  r_{12} + r_{12} r^{+}_{12}  k_2 - k_2 r^{+}_{12}  r_{12} \Bigr)\\
 &+ \bnu^2 \Bigl( [m_{12}, r^{+}_{12}] + [r_{12}, m^{+}_{12}] \Bigr) \\
 &+ 4 \Bigl( [r_{12}, k_1 \, k_2] + k_1 r^{+}_{12} k_2 - k_2 r^{+}_{12} k_1 \Bigr)=0\,.
 \end{aligned}
 }
 \end{array}
 \eq
By (\ref{q222}) the last commutator in (\ref{q233}) vanishes. This gives the
linear classical reflection equation
 \beq\label{q235}
 \begin{array}{c}
 \displaystyle{
 [k_1+k_2,r_{12}]+
 [k_2-k_1,r^{+}_{12}]=0\,.
 }
 \end{array}
 \eq
In (\ref{q234}) the terms containing $m_{12}$ and $m^+_{12}$ simplify by
(\ref{q223}) and (\ref{q222}). Together with the second line of (\ref{q234})
they give the anticommutator of $r_{12}+r^+_{12}$ with the left hand side
of (\ref{q235}) multiplied by $-\bnu$. Thus we obtain the quadratic
classical reflection equation
 \beq\label{q236}
 \begin{array}{c}
 \displaystyle{
 [k_1k_2,r_{12}]+\,k_2r^{+}_{12}k_1
 -k_1r^{+}_{12}k_2=\frac{1}{2}\bnu [r_{12},l_1+l_2]+\frac{1}{2}\bnu[r^{+}_{12},l_2-l_1]\,.
 }
 \end{array}
 \eq
%
%The calculation for $\bnu\neq0$ extends to $\bnu=0$ by continuity.

\paragraph{Derivation from the four-term relation.}
We give a second derivation of (\ref{q235}) and (\ref{q236}) which
does not use the quantum reflection equation. We retain the symmetry
and unitarity assumptions (\ref{q209})--(\ref{q211}).

\begin{lemma}
The following identity holds
 \beq\label{q237}
 \begin{array}{c}
 \displaystyle{
 k_1\,r_{12}-r_{12}\,k_2+r^+_{12}\,k_1+k_2\,r^+_{12}=l_1+l_2+\bnu(m_{12}+m^+_{12})\,.
 }
 \end{array}
 \eq
\end{lemma}
\begin{proof}
Substitute $\rho=\hbar$, $\mu=\hbar/2$, $z=z_1$ and $w=z_2$ into
(\ref{q215}) and move the left-hand side to the right. From
(\ref{q216})--(\ref{q218}) the four products expand as
\begin{equation*}
\begin{aligned}
\tilde{K}_1^{\hbar}R_{12}^{-\hbar/2}
&=-\frac{\bnu}{\hbar^2}+\frac1{\hbar}\Big(\frac{\bnu}{2}\,r_{12}-2k_1\Big)
+k_1r_{12}-2l_1-\frac{\bnu}{4}\,m_{12}+O(\hbar),
\\
\tilde{R}_{12}^{\hbar/2}\tilde{K}_1^{\hbar/2}
&=\frac{2\bnu}{\hbar^2}+\frac1{\hbar}\Big(2k_1+\bnu\,r^+_{12}\Big)
+r^+_{12}k_1+l_1+\frac{\bnu}{2}\,m^+_{12}+O(\hbar),
\\
\tilde{K}_2^{-\hbar/2}\tilde{R}_{12}^{3\hbar/2}
&=-\frac{2\bnu}{3\hbar^2}+\frac1{\hbar}\Big(-\bnu\,r^+_{12}+\frac23\,k_2\Big)
+k_2r^+_{12}-\frac13\,l_2-\frac{3\bnu}{2}\,m^+_{12}+O(\hbar),
\\
-R_{12}^{3\hbar/2}\tilde{K}_2^{\hbar}
&=-\frac{\bnu}{3\hbar^2}+\frac1{\hbar}\Big(-\frac23\,k_2-\frac{\bnu}{2}\,r_{12}\Big)
-r_{12}k_2-\frac23\,l_2-\frac{3\bnu}{4}\,m_{12}+O(\hbar).
\end{aligned}
\end{equation*}
The coefficients of $\hbar^{-2}$ and $\hbar^{-1}$ cancel, and the
coefficient of $\hbar^{0}$ is the identity (\ref{q237}).
\end{proof}

\begin{proposition}
Identity (\ref{q237}) implies the linear classical reflection equation (\ref{q235}).
\end{proposition}
\begin{proof}
Conjugating (\ref{q237}) by the permutation matrix $P_{12}$, interchanging
$z_1$ and $z_2$ and using (\ref{q220}), (\ref{q221}) we get
 \beq\label{q238}
 \begin{array}{c}
 \displaystyle{
 -k_2\,r_{12}+r_{12}\, k_1+r^+_{12}\,k_2+k_1\,r^+_{12}=l_1+l_2+\bnu(m_{12}+m^+_{12})\,.
 }
 \end{array}
 \eq
Subtracting (\ref{q238}) from (\ref{q237}) gives (\ref{q235}).
\end{proof}

\begin{proposition}
Under (\ref{q220}), (\ref{q221}), (\ref{q224}) and (\ref{q225}),
identity (\ref{q237}) implies the following relations
 \beq\label{q239}
 \begin{array}{c}
 \displaystyle{
 [k_1,r_{12}+r^+_{12}]_{+}+[k_2, r^+_{12}-r_{12}]_{+}= 2(l_1+l_2)+2\bnu(m_{12}+m^+_{12})\,,
 }
 \end{array}
 \eq
 \beq\label{q240}
 \begin{array}{c}
 \displaystyle{
 [k_1\,k_2,r_{12}]+\,k_2r^{+}_{12}k_1
 -k_1r^{+}_{12}k_2=\bnu[m_{12}+m^+_{12},k_1]+\bnu[l_1, r^+_{12}]\,,
 }
 \end{array}
 \eq
 \beq\label{q241}
 \begin{array}{c}
 \displaystyle{
 [k_1\,k_2,r_{12}]+\,k_2r^{+}_{12}k_1
 -k_1r^{+}_{12}k_2=\bnu[k_2,m_{12}+m^+_{12}]+\bnu[r^+_{12},l_2]\,.
 }
 \end{array}
 \eq
\end{proposition}
\begin{proof}
Adding (\ref{q237}) and (\ref{q238}) gives (\ref{q239}).
To obtain (\ref{q240}), multiply (\ref{q237}) on the right by $k_1$
and (\ref{q238}) on the left by $k_1$, subtract the second equality from
the first and use (\ref{q224}). Similarly, multiplying (\ref{q237}) on the
left by $k_2$ and (\ref{q238}) on the right by $k_2$ gives (\ref{q241}).
\end{proof}

\begin{proposition}
Under the same assumptions, (\ref{q237}) implies the quadratic
classical reflection equation (\ref{q236}).
\end{proposition}
\begin{proof}
Take the commutator of (\ref{q239}) with $k_1-k_2$.
Using $[r^+_{12},k_1-k_2]=[r_{12},k_1+k_2]$ from (\ref{q235})
and $[k_1,k_2]=0$, the left-hand side becomes
$[r_{12},(k_1-k_2)^2]+[r_{12},(k_1+k_2)^2]=2[r_{12},k_1^2+k_2^2]$.
On the right-hand side, $[l_1+l_2,k_1-k_2]=0$ by (\ref{q225}), so one obtains
\[
[r_{12},k_1^2+k_2^2]=\bnu[m_{12}+m^+_{12},k_1-k_2].
\]
By (\ref{q224}) the left-hand side equals $\bnu[r_{12},l_1+l_2]$.
Substituting the resulting identity into the sum of (\ref{q240}) and
(\ref{q241}) yields (\ref{q236}).
\end{proof}

%%%%%%%%%%%%%%%%%%%%%%%%%%%%%%%%%%%%%%%%%%%%%%%%%%%%%%%%%%%%%%%%%%%%%%%%%%%%%%%%%%%%%%%%%%%%%%%%%
%%%%%%%%%%%%%%%%%%%%%%%%%%%%%%%%%%%%%%%%%%%%%%%%%%%%%%%%%%%%%%%%%%%%%%%%%%%%%%%%%%%%%%%%%%%%%%%%%
\section{Quantum and non-autonomous Calogero-Inozemtsev system}\label{sec3}
\setcounter{equation}{0}
\subsection{Classical \texorpdfstring{$R$}{R}-matrix-valued Lax pair}
Let us recall the $R$-matrix-valued Lax pair for the classical Calogero-Inozemtsev
Hamiltonian (\ref{q118}) obtained in \cite{MMZ,MMZ2}.
We use the Poisson brackets $\{p_i,q_j\}=\delta_{ij}$,
$\{p_i,p_j\}=\{q_i,q_j\}=0$ and the notation (\ref{q201}).
In addition to (\ref{q108}) we use
 \beq\label{q301}
 \begin{array}{c}
 \displaystyle{
 \tilde F^z_{ij}(x)=\p_x\tilde R^z_{ij}(x)\,,\qquad
 \tilde Y_i^z(x)=\p_x\tilde K_i^z(x)\,,\qquad
 \tilde F^0_{ij}(x)=\p_x\tilde r_{ij}(x)\,,\qquad
 \tilde Y_i^0(x)=\p_x k_i(x)\,.
 }
 \end{array}
 \eq
The last two equalities follow from (\ref{q217}) and (\ref{q218})
since the residues at $z=0$ are independent of $x$.
As in (\ref{q201}), we omit the arguments $q_{ij}$, $q_{ij}^+$ and $q_i$
of $F^z_{ij}$, $\tilde F^z_{ij}$ and $\tilde Y_i^z$, respectively.

The Lax pair consists of $2n\times 2n$ matrices with entries in
$\Mat^{\otimes n}$. In terms of $n\times n$ blocks it is written as
 \beq\label{q302}
 \begin{array}{c}
 \displaystyle{
 \mL(z)=\mat{\mL^{11}(z)}{\mL^{12}(z)}
             {\mL^{21}(z)}{\mL^{22}(z)}\,,\qquad
 \mM(z)=\mat{\mM^{11}(z)}{\mM^{12}(z)}
             {\mM^{21}(z)}{\mM^{22}(z)}+1_{2n}\otimes\mH\,,
 }
 \end{array}
 \eq
where
 \beq\label{q303}
 \begin{array}{c}
 \displaystyle{
 \mL^{11}_{ij}(z)=\delta_{ij}p_i+g(1-\delta_{ij})R^z_{ij}\,,\qquad
 \mL^{12}_{ij}(z)=\delta_{ij}\tilde K_i^z+g(1-\delta_{ij})\tilde R^z_{ij}\,,
 }
 \\ \ \\
 \displaystyle{
 \mL^{21}_{ij}(z)=-\delta_{ij}\tilde K_i^{-z}-g(1-\delta_{ij})\tilde R^{-z}_{ij}\,,\qquad
 \mL^{22}_{ij}(z)=-\delta_{ij}p_i-g(1-\delta_{ij})R^{-z}_{ij}\,,
 }
 \end{array}
 \eq
 \beq\label{q304}
 \begin{array}{c}
 \displaystyle{
 \mM^{11}_{ij}(z)=\delta_{ij}A_i+g(1-\delta_{ij})F^z_{ij}\,,\qquad
 \mM^{12}_{ij}(z)=\frac12\,\delta_{ij}\tilde Y_i^z+g(1-\delta_{ij})\tilde F^z_{ij}\,,
 }
 \\ \ \\
 \displaystyle{
 \mM^{21}_{ij}(z)=\frac12\,\delta_{ij}\tilde Y_i^{-z}+g(1-\delta_{ij})\tilde F^{-z}_{ij}\,,\qquad
 \mM^{22}_{ij}(z)=\delta_{ij}A_i+g(1-\delta_{ij})F^{-z}_{ij}\,,
 }
 \end{array}
 \eq
 \beq\label{q305}
 \begin{array}{c}
 \displaystyle{
 A_i=-\frac12\,\tilde Y_i^0-g\sum\limits_{k\neq i}
 \Big(F^0_{ik}+\tilde F^0_{ik}\Big)\,,
 }
 \end{array}
 \eq
  \beq\label{q321}
  \begin{array}{c}
  \displaystyle{
\mH=g\sum_{k<l}^n \Big(F^0_{kl}(q_{kl})+{\ti F}^0_{kl}(q_{kl}^+)\Big)+
\frac12\sum\limits_{k=1}^n \tilde{Y}_k^0(q_k)\,.
 }
 \end{array}
 \eq
The term $1_{2n}\otimes\mH$ in (\ref{q302}) is the analogue of
$g\,1_n\otimes\mF^0$ in (\ref{q107}). In particular, $A_i+\mH$
contains only terms with indices different from $i$.
Hence it is independent of $q_i$ and commutes with $\tilde K_i^z$.
For $N=1$ the term $1_{2n}\otimes\mH$ is scalar and one recovers
Takasaki's Lax pair \cite{Ta} up to this term.

The Lax equation \cite{MMZ}
 \beq\label{q306}
 \begin{array}{c}
 \displaystyle{
 \dot{\mL}(z)=\{H^{\hbox{\tiny{CI}}},\mL(z)\}=[\mL(z),\mM(z)]
 }
 \end{array}
 \eq
reproduces the equations of motion
 \beq\label{q307}
 \begin{array}{c}
 \displaystyle{
 \dot q_i=p_i\,,\qquad
 \dot p_i=g^2\sum\limits_{j\neq i}
 \Big(\wp'(q_{ij})+\wp'(q_{ij}^+)\Big)
 +\frac12\sum\limits_{a=0}^3\bar\nu_a^2\wp'(q_i+\Om_a)\,.
 }
 \end{array}
 \eq
The proof uses $R$- and $K$-matrix identities. For instance,
 \beq\label{q309}
 \begin{array}{c}
 \displaystyle{
 R^z_{ij}\tilde F^z_{jk}-F^z_{ij}\tilde R^z_{jk}
 =\tilde F^0_{jk}\tilde R^z_{ik}-\tilde R^z_{ik}F^0_{ij}
 }
 \end{array}
 \eq
Another useful relation is
 \begin{equation}\label{q3091}
 \begin{array}{c}
 \displaystyle{
 \tilde R^z_{ij}\tilde K_j^{-z}+\tilde K_i^z\tilde R^{-z}_{ij}
 = k_j R^z_{ij}-R^z_{ij}k_i+\bnu\p_z R^z_{ij}\,,
 }
 \\ \ \\
 \displaystyle{
 R^z_{ij}\tilde K_j^z-\tilde K_i^z R^{-z}_{ij}
 =\tilde R^z_{ij}k_i+k_j\tilde R^z_{ij}-\bnu\p_z\tilde R^z_{ij}\,.
 }
 \end{array}
 \end{equation}

\subsection{Quantum Calogero-Inozemtsev system}
Quantizing the momenta in (\ref{q118}) we obtain the Hamiltonian
 \beq\label{q310}
 \begin{array}{c}
 \displaystyle{
 \hat H^{\hbox{\tiny{CI}}}=
 \frac12\sum\limits_i\hat p_i^2
 -g^2\sum\limits_{i<j}\Big(\wp(q_i-q_j)+\wp(q_i+q_j)\Big)
 -\frac12\sum\limits_i\sum\limits_{a=0}^3\bar\nu_a^2\wp(q_i+\Om_a)\,,
 }
 \end{array}
 \eq
where $\hat p_i=-\imath\h\p_{q_i}$.
\begin{proposition}
The quantum Calogero-Inozemtsev system admits the $R$-matrix-valued Lax
representation $[\hat H^{\hbox{\tiny{CI}}}{\rm Id},\hat\mL(z)]=[\hat\mL(z),\hat\mM(z)]$ with
    \beq\label{q311}
  \begin{array}{c}
  \displaystyle{
\hat\mL(z)=\mat{\hat\mL^{11}(z)}{\hat\mL^{12}(z)}{\hat\mL^{21}(z)}{\hat\mL^{22}(z)}\,,\qquad
\hat\mM(z)=-\imath\h\mat{\mM^{11}(z)}{\mM^{12}(z)}{\mM^{21}(z)}{\mM^{22}(z)}-\imath\h\,1_{2n}\otimes\mH\,.
 }
 \end{array}
 \eq
The entries of the blocks $\hat\mL^{ab}(z)$, $a,b=1,2$, are given by
  \beq\label{q312}
  \begin{array}{c}
  \displaystyle{
\hat\mL^{11}_{ij}(z)=\delta_{ij}\hat{p}_i+g(1-\delta_{ij})R_{ij}^z(q_{ij})\,,
 }
 \end{array}
 \eq
  \beq\label{q313}
  \begin{array}{c}
  \displaystyle{
\hat\mL^{12}_{ij}(z)=\delta_{ij}\tilde{K}^z_i(q_i)+g(1-\delta_{ij})\tilde{R}^z_{ij}(q^+_{ij})\,,
 }
 \end{array}
 \eq
  \beq\label{q314}
  \begin{array}{c}
  \displaystyle{
\hat\mL^{21}_{ij}(z)=-\delta_{ij}\tilde{K}^{-z}_i(q_i)-g(1-\delta_{ij})\tilde{R}^{-z}_{ij}(q^+_{ij})\,,
 }
 \end{array}
 \eq
  \beq\label{q315}
  \begin{array}{c}
  \displaystyle{
\hat\mL^{22}_{ij}(z)=-\delta_{ij}\hat{p}_i-g(1-\delta_{ij})R^{-z}_{ij}(q_{ij})
 }
 \end{array}
 \eq
and the entries of the blocks $\mM^{ab}(z)$ are given by (\ref{q304})-(\ref{q321}), as in the classical case.
\end{proposition}
The proof almost repeats the calculation for the classical Lax pair \cite{MMZ}.

\subsection{Heat equations and non-autonomous Calogero-Inozemtsev system}

\paragraph{Heat equations.}
We differentiate at fixed arguments and fixed coupling constants.
In (\ref{q717}), (\ref{q718}) and (\ref{q720}) this includes differentiating
the shifts $\om_\al$ and $\Om_a$. The derivatives of the shifts match
the derivatives of the exponential factors with respect to $z$.
The heat equation (\ref{q706}) then gives
 \beq\label{q322}
 \begin{array}{c}
 \displaystyle{
 2\pi\imath\p_\tau R_{12}^\h(z)=N\p_z\p_\h R_{12}^\h(z)\,,
 }
 \end{array}
 \eq
 \beq\label{q323}
 \begin{array}{c}
 \displaystyle{
 2\pi\imath\p_\tau \tilde{R}_{12}^\h(z)=N\p_z\p_\h \tilde{R}_{12}^\h(z)\,,
 }
 \end{array}
 \eq
 \beq\label{q324}
 \begin{array}{c}
 \displaystyle{
 2\pi\imath\p_\tau \tilde{K}^\h(z)=\frac{N}{2}\p_z\p_\h \tilde{K}^\h(z)\,.
 }
 \end{array}
 \eq
The factor $1/2$ in (\ref{q324}) is due to the argument $2z$ of $\phi$ in
(\ref{q720}). Comparing the constant terms in $\hbar$ and using
(\ref{q216})--(\ref{q218}) gives
 \beq\label{q325}
 \begin{array}{c}
 \displaystyle{
 \frac{2\pi\imath}{N}\p_\tau r_{12}(z) =\p_z m_{12}(z)\,,
 }
 \end{array}
 \eq
 \beq\label{q326}
 \begin{array}{c}
 \displaystyle{
 \frac{2\pi\imath}{N}\p_\tau \tilde{r}_{12}(z) =\p_z \tilde{m}_{12}(z)\,,
 }
 \end{array}
 \eq
 \beq\label{q327}
 \begin{array}{c}
 \displaystyle{
 \frac{2\pi\imath}{N}\p_\tau k(z) = \frac{1}{2}\p_z l(z)\,.
 }
 \end{array}
 \eq

\paragraph{Classical isomonodromy equation.}
We now apply the Painlev\'e-Calogero correspondence \cite{LO2,TaRev}.
In the spectral parameter of (\ref{q302}) the monodromy-preserving
equation is
 \beq\label{q328}
 \begin{array}{c}
 \displaystyle{
 2\pi\imath\frac{d}{d\tau}\mL(z)-N\p_z\mM(z)=[\mL(z),\mM(z)]\,.
 }
 \end{array}
 \eq
This is the compatibility condition for the linear problem
 \beq\label{q329}
 \begin{array}{l}
 \displaystyle{
 \Big(N\p_z+\mL(z)\Big)\Phi=0\,,
 }
 \\ \ \\
  \displaystyle{
 \Big(2\pi\imath\frac{d}{d\tau}+\mM(z)\Big)\Phi=0\,.
 }
 \end{array}
 \eq
\begin{proposition}
For generic coupling constants equation (\ref{q328}) is equivalent to
the non-autonomous Calogero-Inozemtsev system
 \beq\label{q331}
 \begin{array}{c}
 \displaystyle{
 2\pi\imath\frac{dq_i}{d\tau}=p_i\,,\qquad
 2\pi\imath\frac{dp_i}{d\tau}=
 g^2\sum\limits_{j\neq i}\Big(\wp'(q_{ij})+\wp'(q_{ij}^+)\Big)
 +\frac12\sum\limits_{a=0}^3\bar\nu_a^2\wp'(q_i+\Om_a)\,.
 }
 \end{array}
 \eq
\end{proposition}
With respect to the classical Lax equation (\ref{q306}), the proof of this statement uses additionally only
 \beq\label{q332}
 \begin{array}{c}
 \displaystyle{
 2\pi\imath\p_\tau\mL(z)=N\p_z\mM(z)\,,
 }
 \end{array}
 \eq
which follows from the relations (\ref{q322})--(\ref{q324}).

For $N=1$ we recover the isomonodromic Lax pair of Takasaki \cite{Ta}
up to the scalar term in (\ref{q302}). The equations of motion
(\ref{q331}) are independent of $N$. They give the $n$-particle
generalization of the sixth Painlev\'e equation \cite{TaRev}.
In particular, for $n=1$ (see also \cite{LOZ15,Z04}) we get its elliptic form
 \beq\label{q334}
 \begin{array}{c}
 \displaystyle{
 (2\pi\imath)^2\frac{d^2q}{d\tau^2}=
 \frac12\sum\limits_{a=0}^3\bar\nu_a^2\wp'(q+\Om_a|\tau)\,.
 }
 \end{array}
 \eq

Let us verify that the monodromy matrices of (\ref{q329}) are independent
of $\tau$. By (\ref{q702}) and (\ref{q717})--(\ref{q719}) both matrices
in (\ref{q302}) are periodic in $z$ with period $N$. Under the shift
$z\to z+N\tau$ the multipliers of $R^z_{ij}$, $\tilde R^z_{ij}$ and
$\tilde K_i^z$ are $e^{-2\pi\imath q_{ij}}$, $e^{-2\pi\imath q_{ij}^+}$
and $e^{-4\pi\imath q_i}$, respectively. Hence
 \beq\label{q335}
 \begin{array}{c}
 \displaystyle{
 \mL(z+N\tau)=G\mL(z)G^{-1}\,,\qquad
 G=\exp\Big(-2\pi\imath\,{\rm diag}(q_1,\ldots,q_n,-q_1,\ldots,-q_n)\Big)
 \otimes{\rm Id}\,.
 }
 \end{array}
 \eq
Differentiating the multipliers with respect to the arguments of the
$R$- and $K$-matrices and using $2\pi\imath\,dq_i/d\tau=p_i$ we obtain
 \beq\label{q336}
 \begin{array}{c}
 \displaystyle{
 \mM(z+N\tau)+2\pi\imath\,\mL(z+N\tau)
 =G\mM(z)G^{-1}-2\pi\imath\,\frac{dG}{d\tau}G^{-1}\,.
 }
 \end{array}
 \eq
The second term on the left hand side of (\ref{q336}) accounts for the
derivative of the period $N\tau$ in $\Phi(z+N\tau)$. Thus, if $\Phi(z)$
is a fundamental solution of (\ref{q329}), then $\Phi(z+N)$ and
$G^{-1}\Phi(z+N\tau)$ solve the same two equations. The corresponding
monodromy matrices $\Phi^{-1}(z)\Phi(z+N)$ and
$\Phi^{-1}(z)G^{-1}\Phi(z+N\tau)$ are therefore constant.
%Analytic continuation around a pole also preserves both equations
%when the loop is deformed together with the pole.

\paragraph{Quantum isomonodromy equation.}
We use this term for the compatibility of two differential operators
acting also on the particle coordinates. For quantum linear problems
associated with Painlev\'e equations see \cite{Sul,ZZ,NY}. Here we use the quantum Lax pair (\ref{q311}) and the Hamiltonian
(\ref{q310}). The momenta $\hat p_i=-\imath\h\p_{q_i}$ act on functions
of the independent variables $q_1,\ldots,q_n$.

\begin{proposition}
The two differential operators in the following system commute
 \beq\label{q337}
 \begin{array}{l}
 \displaystyle{
 \Big(N\p_z+\hat\mL(z)\Big)\Phi=0\,,
 }
 \\ \ \\
 \displaystyle{
 \Big(2\pi\h\p_\tau+\hat H^{\hbox{\tiny{CI}}}{\rm Id}+\hat\mM(z)\Big)\Phi=0\,,
 }
 \end{array}
 \eq
where $\Phi=\Phi(z,q_1,\ldots,q_n,\tau)$ takes values in
$\mC^{2n}\otimes(\mC^N)^{\ox n}$.
\end{proposition}
The proof is similar to the previous versions of zero-curvature equations with $\mL(z)$, $\mM(z)$.
The commutativity of the differential operators in (\ref{q337}) is
equivalent to the quantum isomonodromy equation
 \beq\label{q338}
 \begin{array}{c}
 \displaystyle{
 2\pi\h\p_\tau\hat\mL(z)+[\hat H^{\hbox{\tiny{CI}}}{\rm Id},\hat\mL(z)]
 -N\p_z\hat\mM(z)=[\hat\mL(z),\hat\mM(z)]\,.
 }
 \end{array}
 \eq
%

%%%%%%%%%%%%%%%%%%%%%%%%%%%%%%%%%%%%%%%%%%%%%%%%%%%%%%%%%%%%%%%%%%%%%%%%%%%%%%%%%%%%%%%%%%%%%%%%%
%%%%%%%%%%%%%%%%%%%%%%%%%%%%%%%%%%%%%%%%%%%%%%%%%%%%%%%%%%%%%%%%%%%%%%%%%%%%%%%%%%%%%%%%%%%%%%%%%
\section{Boundary Knizhnik-Zamolodchikov equations}\label{sec4}
\setcounter{equation}{0}

%\subsection{KZ-connections}
Let $\h\neq0$. We work locally in the variables $z_1,\ldots,z_n,\tau$,
with $\mathop{\rm Im}\tau>0$, away from the divisors
$z_i\pm z_j\in\mZ+\tau\mZ$ for $i\neq j$ and $2z_i\in\mZ+\tau\mZ$.
The function $\psi$ takes values in $(\mC^N)^{\ox n}$ and $\p_i=\p_{z_i}$.
All coupling constants are independent of $z_i$ and $\tau$.
In the notation (\ref{q219}) the equations are
 \beq\label{q401}
 \begin{array}{c}
 \displaystyle{
 \nabla_i\psi=0\,,\qquad \nabla_i=\h\p_i+{\bf H}_i\,,\qquad
 {\bf H}_i=\nu\sum\limits_{j\neq i}\Big(r_{ij}+r^+_{ij}\Big)+\bnu k_i\,,\qquad i=1,\ldots,n\,,
 }
 \end{array}
 \eq
 \beq\label{q402}
 \begin{array}{c}
 \displaystyle{
 \nabla_\tau\psi=0\,,\qquad \nabla_\tau=\frac{2\pi\imath}{N}\h\p_\tau+{\bf H}_\tau\,,\qquad
 {\bf H}_\tau=\nu\sum\limits_{i<j}\Big(m_{ij}+m^+_{ij}\Big)+\frac{\bnu}{2}\sum\limits_{i=1}^n l_i\,.
 }
 \end{array}
 \eq
Here $\nu$ is the pair coupling and $\bnu=2\bar{\nu'}_0$ is fixed by
the residue in (\ref{q218}).

\begin{theorem}
The boundary KZ connection (\ref{q401}), (\ref{q402}) is flat
 \beq\label{q403}
 \begin{array}{c}
 \displaystyle{
 [\nabla_i,\nabla_j]=0\,,\qquad [\nabla_i,\nabla_\tau]=0\,.
 }
 \end{array}
 \eq
\end{theorem}
\begin{proof}
By (\ref{q220}), (\ref{q221}) and (\ref{q325})--(\ref{q327}),
 \beq\label{q404}
 \begin{array}{c}
 \displaystyle{
 \p_i {\bf H}_j=\p_j {\bf H}_i\quad (i\neq j)\,,\qquad
 \p_i {\bf H}_\tau=\frac{2\pi\imath}{N}\p_\tau {\bf H}_i\,.
 }
 \end{array}
 \eq
In $[{\bf H}_i,{\bf H}_j]$ the terms with three distinct indices cancel by
(\ref{q226}), (\ref{q228}), while $[r_{ij},r^+_{ij}]=0$ by (\ref{q222}).
The remaining terms give
 \beq\label{q405}
 \begin{array}{c}
 \displaystyle{
 [{\bf H}_i,{\bf H}_j]=\nu\bnu\Big([r_{ij},k_i+k_j]+[r^+_{ij},k_j-k_i]\Big)=0
 }
 \end{array}
 \eq
by (\ref{q235}). In $[{\bf H}_i,{\bf H}_\tau]$ the terms with three distinct indices
cancel in pairs by (\ref{q229}) and (\ref{q231}). Using (\ref{q222}) and
(\ref{q225}) for the terms with coinciding indices we get
 \beq\label{q406}
 \begin{array}{c}
 \displaystyle{
 [{\bf H}_i,{\bf H}_\tau]=\nu\bnu\sum\limits_{j\neq i}
 \Big([k_i,m_{ij}+m^+_{ij}]+\frac12[r_{ij}+r^+_{ij},l_i+l_j]\Big)\,.
 }
 \end{array}
 \eq
The equality of the right hand sides of (\ref{q236}) and (\ref{q240}) yields
 \beq\label{q407}
 \begin{array}{c}
 \displaystyle{
 \bnu[k_i,m_{ij}+m^+_{ij}]=-\frac{\bnu}{2}[r_{ij}+r^+_{ij},l_i+l_j]\,.
 }
 \end{array}
 \eq
Substitution into (\ref{q406}) gives $[{\bf H}_i,{\bf H}_\tau]=0$.
Together with (\ref{q404}) this proves (\ref{q403}).
No division by $\bnu$ is needed.
\end{proof}

The commuting operators ${\bf H}_i,{\bf H}_\tau$ are Hamiltonians of the boundary elliptic Gaudin model.

%%%%%%%%%%%%%%%%%%%%%%%%%%%%%%%%%%%%%%%%%%%%%%%%%%%%%%%%%%%%%%%%%%%%%%%%%%%%%%%%%%%%%%%%%%%%%%%%%
%%%%%%%%%%%%%%%%%%%%%%%%%%%%%%%%%%%%%%%%%%%%%%%%%%%%%%%%%%%%%%%%%%%%%%%%%%%%%%%%%%%%%%%%%%%%%%%%%
\section{\texorpdfstring{${\rm BC}_n$}{BCn} model of interacting tops}\label{sec5}
\setcounter{equation}{0}
\subsection{Classical interacting tops}

Let us recall the rank-one reduction of the one-orbit model of
\cite{DZ}. As in (\ref{q101}), the $i$-th particle carries
a spin matrix $S^i\in\Mat$. In the notation of \cite{DZ} these matrices
are the diagonal blocks of the rank-one matrix $\mathcal A$,
 \beq\label{q501}
 \begin{array}{c}
 \displaystyle{
 \mathcal A^{ij}_{ab}=\xi^i_a\eta^j_b\,,\qquad
 S^i_{ab}=\mathcal A^{ii}_{ab}=\xi^i_a\eta^i_b\,,\qquad
 \tr S^i=\sum\limits_{a=1}^N\xi^i_a\eta^i_a=g\,.
 }
 \end{array}
 \eq
The canonical brackets $\{\xi^i_a,\eta^j_b\}=\delta^{ij}\delta_{ab}$
give the Lie-Poisson brackets
 \beq\label{q502}
 \begin{array}{c}
 \displaystyle{
 \{S^i_1,S^j_2\}=\delta^{ij}[P_{12},S^i_1]\,,\qquad
 \{S^i_{ab},S^j_{cd}\}=\delta^{ij}
 \Big(\delta_{ad}S^i_{cb}-\delta_{bc}S^i_{ad}\Big)\,.
 }
 \end{array}
 \eq
Fixing the traces
in (\ref{q501}) and taking the quotient by
$(\xi^i,\eta^i)\mapsto(t_i\xi^i,t_i^{-1}\eta^i)$ gives a product of $n$
coadjoint orbits of dimension $2N-2$ each.

To distinguish the four parameters of the $K$-matrix from the pair coupling
$\nu$ in (\ref{q401}), we denote them in this section by
$\mu=(\mu_0,\mu_1,\mu_2,\mu_3)$. Let $\bar\mu$ be given by (\ref{q709})
with $\nu_a$ replaced by $\mu_a$. We write $k(q|\mu)$ for the constant term
in (\ref{q218}) with the same substitution. Following \cite{DZ}, put
 \beq\label{q503}
 \begin{array}{c}
 \displaystyle{
 u_N(q|\mu)=\sum\limits_{a=0}^3\bar\mu_a^2\wp(q+\Om_a)\,,\qquad
 \tilde Y^0(q|\mu)=\p_q k(q|\mu)\,.
 }
 \end{array}
 \eq
The Hamiltonian of the interacting tops of type $\mathrm{BC}_n$ is
\cite[{\rm (6.6)}]{DZ}
 \beq\label{q504}
 \begin{array}{c}
 \displaystyle{
 \mH^{\hbox{\tiny{BC-tops}}}=
 \frac12\sum\limits_{i=1}^n\Big(p_i^2-u_N(q_i|\mu)\Big)
 +\sum\limits_{i=1}^n H^{\hbox{\tiny{top}}}(S^i)+
 }
 \\ \ \\
 \displaystyle{
 +\frac12\sum\limits_{i=1}^n
 \Big(\tr_{12}\Big(\tilde F^0_{12}(2q_i)S^i_1S^i_2\Big)
 +\tr\Big(S^i\tilde Y^0(q_i|\mu)\Big)\Big)+
 }
 \\ \ \\
 \displaystyle{
 +\sum\limits_{i<j}\tr_{12}\Big(\Big(F^0_{12}(q_i-q_j)+
 \tilde F^0_{12}(q_i+q_j)\Big)S^i_1S^j_2\Big)\,.
 }
 \end{array}
 \eq
Here $H^{\hbox{\tiny{top}}}$ is defined in (\ref{q105}).
The terms depending on $q_i+q_j$ describe the interaction with the reflected
particle at $-q_j$. The term with argument $2q_i$ is the interaction of
the $i$-th top with its own reflection. The factor $1/2$ in this term
will be important in the quantization.

For $N=1$ we have $S^i=g$. In this case, by \cite{DZ},
 \beq\label{q505}
 \begin{array}{c}
 \displaystyle{
 F^0(x)=\tilde F^0(x)=c_\tau-\wp(x)\,,\qquad
 m(0)=c_\tau=\frac{\vth'''(0)}{3\vth'(0)}\,,
 }
 \\ \ \\
 \displaystyle{
 \tilde Y^0(q|\mu)=\sum\limits_{a=0}^3\lambda_a\Big(c_\tau-\wp(q+\Om_a)\Big)\,,
 \qquad (\lambda_0,\lambda_1,\lambda_2,\lambda_3)
 =(\bar\mu_0,\bar\mu_1,-\bar\mu_2,\bar\mu_3)\,.
 }
 \end{array}
 \eq
Using $4\wp(2q)=\sum_{a=0}^3\wp(q+\Om_a)$ in (\ref{q504}) we obtain,
up to a term independent of $p_i,q_i$,
 \beq\label{q506}
 \begin{array}{c}
 \displaystyle{
 \frac12\sum\limits_{i=1}^n p_i^2
 -g^2\sum\limits_{i<j}\Big(\wp(q_i-q_j)+\wp(q_i+q_j)\Big)
 -\frac12\sum\limits_{i=1}^n\sum\limits_{a=0}^3
 \Big(\lambda_a+\frac g2\Big)^2\wp(q_i+\Om_a)\,.
 }
 \end{array}
 \eq
The omitted term is $n c_\tau(ng^2+g\sum_a\lambda_a/2)$.
Thus the physical boundary couplings in (\ref{q118}) are $\lambda_a+g/2$
in this reduction.

\subsection{Quantum interacting tops}

\paragraph{Fundamental representation.}
Consider the quantization of (\ref{q504}) described in
\cite{DZ}. We use $\hat p_i=-\imath\h\p_{q_i}$ as in
(\ref{q113}). In the fundamental representation on $(\mC^N)^{\ox n}$
the spin variables are replaced by
 \beq\label{q507}
 \begin{array}{c}
 \displaystyle{
 S^i_{ab}\ \longrightarrow\ \hat S^i_{ab}=e^{(i)}_{ba}\,,\qquad
 \hat S^i_0=\sum\limits_{a,b=1}^N e_{ab}^{(0)}\otimes e_{ba}^{(i)}
 =P_{0i}\,.
 }
 \end{array}
 \eq
Here $0$ denotes an auxiliary space. In particular,
$\tr_0\hat S^i_0={\rm Id}$. Since
$[e_{ba},e_{dc}]=\delta_{ad}e_{bc}-\delta_{bc}e_{da}$, the commutator
of the spin generators reproduces the right hand side of (\ref{q502})
with unit normalization. Thus (\ref{q507}) fixes the central spin character and
does not quantize the whole family $\tr S^i=g$ at arbitrary $g$.
Taking the trace over two auxiliary spaces
labelled $1$ and $2$ as in (\ref{q112}), we obtain for
$X_{12}=\sum_\al A_\al\otimes B_\al$
 \beq\label{q508}
 \begin{array}{c}
 \displaystyle{
 \tr_{12}\Big(X_{12}\hat S^i_1\hat S^j_2\Big)
 =\sum\limits_\al A_\al^{(i)} B_\al^{(j)}=X_{ij}\,.
 }
 \end{array}
 \eq
For $i=j$ the two matrices in each summand are multiplied in the same
tensor component in the indicated order. Applying (\ref{q508})
to (\ref{q504}) gives
 \beq\label{q509}
 \begin{array}{c}
 \displaystyle{
 \hat H^{\hbox{\tiny{fund}}}(\mu)=
 \frac12\sum\limits_{i=1}^n\Big(\hat p_i^2-u_N(q_i|\mu)\Big){\rm Id}
 +\sum\limits_{i<j}\Big(F^0_{ij}(q_i-q_j)+\tilde F^0_{ij}(q_i+q_j)\Big)+
 }
 \\ \ \\
 \displaystyle{
 +\frac12\sum\limits_{i=1}^n\Big(m_{ii}(0)+\tilde F^0_{ii}(2q_i)+\tilde Y^0_i(q_i|\mu)\Big)\,.
 }
 \end{array}
 \eq
The first two terms in the last sum are evaluated by the identities
\cite{DZ}
 \beq\label{q510}
 \begin{array}{c}
 \displaystyle{
 m_{ii}(0)=c_\tau\,{\rm Id}\,,\qquad
 \tilde R^z_{ii}(2x)=\frac12\tilde K_i^z(x|\nu^*)\,,\qquad
 \nu^*=(1,1,(-1)^N,1)\,.
 }
 \end{array}
 \eq
Differentiating (\ref{q510}) with respect to $x$ and taking the constant term
at $z=0$ gives
 \beq\label{q512}
 \begin{array}{c}
 \displaystyle{
 \tilde F^0_{ii}(2q_i)=\frac14\tilde Y_i^0(q_i|\nu^*)\,.
 }
 \end{array}
 \eq
Since $\tilde Y^0$ is linear in the boundary parameters, (\ref{q509})
takes the form
 \beq\label{q513}
 \begin{array}{c}
 \displaystyle{
 \hat H^{\hbox{\tiny{fund}}}(\mu)=
 \Big(\frac12\sum\limits_{i=1}^n\Big(\hat p_i^2-u_N(q_i|\mu)\Big)
 +\frac{n c_\tau}{2}\Big){\rm Id}
 +\mH(1|\mu^{\rm eff})\,,\qquad
 \mu^{\rm eff}=\mu+\frac14\nu^*\,,
 }
 \end{array}
 \eq
where we have displayed the dependence of (\ref{q321}) on its parameters,
 \beq\label{q514}
 \begin{array}{c}
 \displaystyle{
 \mH(g|\mu)=g\sum\limits_{i<j}
 \Big(F^0_{ij}(q_i-q_j)+\tilde F^0_{ij}(q_i+q_j)\Big)
 +\frac12\sum\limits_{i=1}^n\tilde Y_i^0(q_i|\mu)\,.
 }
 \end{array}
 \eq
The shift of parameters in (\ref{q513}) affects only the term $\mH$.
The scalar potential $u_N(q_i|\mu)$ retains the original parameters.

\paragraph{Hamiltonian from the quantum Lax equation.}
We now return to the Lax pair (\ref{q311}), in which the pair coupling
$g$ is independent of the boundary parameters.
Let $\hat H^{\hbox{\tiny{CI}}}(g|\mu)$ be the operator (\ref{q310})
with boundary parameters $\mu$. The last term in the matrix $\hat\mM(z)$
in (\ref{q311}) is $-\imath\h\,1_{2n}\otimes\mH(g|\mu)$.
Moving its commutator with $\hat\mL(z)$ to the left hand side of the quantum
Lax equation gives
 \beq\label{q515}
 \begin{array}{c}
 \displaystyle{
 [\hat\mH^{\hbox{\tiny{BC-tops}}}(g|\mu),\hat\mL(z)]
 =[\hat\mL(z),\hat\mM(z)+\imath\h\,1_{2n}\otimes\mH(g|\mu)]\,,
 }
 \\ \ \\
 \displaystyle{
 \hat\mH^{\hbox{\tiny{BC-tops}}}(g|\mu)
 =\hat H^{\hbox{\tiny{CI}}}(g|\mu)\,{\rm Id}-\imath\h\,\mH(g|\mu)\,.
 }
 \end{array}
 \eq
In particular,
 \beq\label{q516}
 \begin{array}{c}
 \displaystyle{
 \hat\mH^{\hbox{\tiny{BC-tops}}}(g|\mu)=
 \Big(\frac12\sum\limits_{i=1}^n\hat p_i^2
 -g^2\sum\limits_{i<j}\Big(\wp(q_i-q_j)+\wp(q_i+q_j)\Big)
 -\frac12\sum\limits_{i=1}^n u_N(q_i|\mu)\Big){\rm Id}-
 }
 \\ \ \\
 \displaystyle{
 -\imath\h g\sum\limits_{i<j}\Big(F^0_{ij}(q_i-q_j)+\tilde F^0_{ij}(q_i+q_j)\Big)
 -\frac{\imath\h}{2}\sum\limits_{i=1}^n\tilde Y_i^0(q_i|\mu)\,.
 }
 \end{array}
 \eq
For $g\neq0$ the identity
$\mH(g|\mu)=g\,\mH(1|\mu/g)$ relates the spin part of (\ref{q516})
to that of (\ref{q513}) with bare parameters $\mu/g-\nu^*/4$.
The scalar part of (\ref{q516}) is fixed by the Calogero-Inozemtsev
Hamiltonian and includes the scalar pair potential. It is (\ref{q516})
that enters the non-stationary Schr\"odinger equation in Section~\ref{sec6}.
The Lax equation (\ref{q515}) alone does not establish the existence
of a complete family of commuting quantum Hamiltonians.

\paragraph{Scalar case.}
For $N=1$ the spin interaction in (\ref{q516}) is scalar.
Using (\ref{q505}) we obtain
 \beq\label{q517}
 \begin{array}{c}
 \displaystyle{
 \left.\hat\mH^{\hbox{\tiny{BC-tops}}}(g|\mu)\right|_{N=1}
 =-\frac{\h^2}{2}\sum\limits_{i=1}^n\p_{q_i}^2
 -g(g-\imath\h)\sum\limits_{i<j}\Big(\wp(q_i-q_j)+\wp(q_i+q_j)\Big)-
 }
 \\ \ \\
 \displaystyle{
 -\frac12\sum\limits_{i=1}^n\sum\limits_{a=0}^3
 \lambda_a(\lambda_a-\imath\h)\wp(q_i+\Om_a)
 -\imath\h n c_\tau\Big((n-1)g+\frac12\sum\limits_{a=0}^3\lambda_a\Big)\,.
 }
 \end{array}
 \eq
%
%Up to the last term, this is one half of the operator $\widehat H$
%following (5.14) in \cite[Section~5.3]{Ch}, with
%$t=-\imath\h$, $c=g$ and $g_a=\lambda_a$ in the notation of that paper.
%The shifts by $-\imath\h$ in (\ref{q517}) come from the term
%$-\imath\h\,\mH$ in (\ref{q515}). The shift by $g/2$ in the classical
%reduction (\ref{q506}) comes from the self-interaction and the term
%linear in $S^i$ in (\ref{q504}).

%%%%%%%%%%%%%%%%%%%%%%%%%%%%%%%%%%%%%%%%%%%%%%%%%%%%%%%%%%%%%%%%%%%%%%%%%%%%%%%%%%%%%%%%%%%%%%%%%
%%%%%%%%%%%%%%%%%%%%%%%%%%%%%%%%%%%%%%%%%%%%%%%%%%%%%%%%%%%%%%%%%%%%%%%%%%%%%%%%%%%%%%%%%%%%%%%%%
\section{Non-stationary Schr\"odinger equation for the interacting tops}\label{sec6}
\setcounter{equation}{0}

We identify $q_i=z_i$ and use the conventions of (\ref{q401}), (\ref{q402}).
The following statement is the $\mathrm{BC}_n$ analogue of (\ref{q117}).

\begin{proposition}
Let $\psi$ be a solution of the boundary KZ equations
(\ref{q401}), (\ref{q402}). For
 \beq\label{q601}
 \begin{array}{c}
 \displaystyle{
 g=-\imath\nu\,,\qquad \mu_a=-\imath\bnu\nu_a\quad (a=0,1,2,3)\,,\qquad
 \kappa=\frac{2\pi}{N}\Big(2\nu(n-1)+\bnu^2\Big)
 }
 \end{array}
 \eq
we have
 \beq\label{q602}
 \begin{array}{c}
 \displaystyle{
 \imath\h \kappa\,\p_\tau\psi=
 \Big(\hat\mH^{\hbox{\tiny{BC-tops}}}(g|\mu)
 -\frac{n\bnu^2}{2}\sum\limits_{a=1}^3\bar{\nu'}_a^{\,2}\wp(\Om_a)\,{\rm Id}\Big)\psi\,,
 }
 \end{array}
 \eq
where $\hat\mH^{\hbox{\tiny{BC-tops}}}$ is the Hamiltonian (\ref{q516}).
\end{proposition}

\begin{proof}
By (\ref{q401}),
 \beq\label{q603}
 \begin{array}{c}
 \displaystyle{
 \h^2\sum\limits_{i=1}^n\p_i^2\psi
 =\Big(\sum\limits_{i=1}^n {\bf H}_i^2-\h\sum\limits_{i=1}^n\p_i {\bf H}_i\Big)\psi\,.
 }
 \end{array}
 \eq
Here $\p_i {\bf H}_i$ denotes the derivative of the matrix ${\bf H}_i$.
By (\ref{q220}) the terms with $i,j$ and $j,i$ give equal contributions
to this derivative. Therefore,
 \beq\label{q604}
 \begin{array}{c}
 \displaystyle{
 \frac12\sum\limits_{i=1}^n\p_i {\bf H}_i=
 \nu\sum\limits_{i<j}\Big(F^0_{ij}(z_i-z_j)+\tilde F^0_{ij}(z_i+z_j)\Big)
 +\frac{\bnu}{2}\sum\limits_{i=1}^n\tilde Y_i^0(z_i)\,.
 }
 \end{array}
 \eq
To compute $\sum_i {\bf H}_i^2$, consider first the terms quadratic in the
$r$-matrices. For each pair $i<j$ the mixed products cancel by
(\ref{q220}). Using (\ref{q223}) we get
 \beq\label{q605}
 \begin{array}{c}
 \displaystyle{
 (r_{ij}+r^+_{ij})^2+(r_{ji}+r^+_{ji})^2
 =4(m_{ij}+m^+_{ij})+2\Big(\wp(z_i-z_j)+\wp(z_i+z_j)\Big){\rm Id}\,.
 }
 \end{array}
 \eq
Grouping the terms for each unordered triple of distinct indices and
applying (\ref{q220}), (\ref{q221}), (\ref{q230}) and (\ref{q232}) we obtain
 \beq\label{q606}
 \begin{array}{c}
 \displaystyle{
 \sum\limits_{{\rm cycl}(i,j,k)}
 [r_{ij}+r^+_{ij},r_{ik}+r^+_{ik}]_+
 =4\Big(m_{ij}+m^+_{ij}+m_{ik}+m^+_{ik}+m_{jk}+m^+_{jk}\Big)\,.
 }
 \end{array}
 \eq
Indeed, upon adding (\ref{q230}) and all three lines of (\ref{q232}),
each of the six $m$-matrices occurs twice with coefficient $2$.
The anticommutators give the negative of the cyclic sum in (\ref{q606}).
Each pair occurs in $n-2$ triples for $n\geq2$. Hence
 \beq\label{q607}
 \begin{array}{c}
 \displaystyle{
 \sum\limits_i\Big(\sum\limits_{j\neq i}(r_{ij}+r^+_{ij})\Big)^2
 =4(n-1)\sum\limits_{i<j}(m_{ij}+m^+_{ij})
 +2\sum\limits_{i<j}\Big(\wp(z_i-z_j)+\wp(z_i+z_j)\Big){\rm Id}\,.
 }
 \end{array}
 \eq
Summing (\ref{q239}) over $i<j$ and using (\ref{q224}) we find
 \beq\label{q608}
 \begin{array}{c}
 \displaystyle{
 \sum\limits_{i\neq j}[k_i,r_{ij}+r^+_{ij}]_+
 =2(n-1)\sum\limits_i l_i+2\bnu\sum\limits_{i<j}(m_{ij}+m^+_{ij})\,,
 }
 \end{array}
 \eq
 \beq\label{q609}
 \begin{array}{c}
 \displaystyle{
 \sum\limits_i k_i^2=\bnu\sum\limits_i l_i+
 \Big(\sum\limits_{i=1}^n\sum\limits_{a=0}^3\bar\nu_a^2\wp(z_i+\Om_a)
 -n\sum\limits_{a=1}^3\bar{\nu'}_a^{\,2}\wp(\Om_a)\Big){\rm Id}\,.
 }
 \end{array}
 \eq
Multiplying (\ref{q607}), (\ref{q608}) and (\ref{q609}) by
$\nu^2$, $\nu\bnu$ and $\bnu^2$, respectively, we obtain
 \beq\label{q610}
 \begin{array}{c}
 \displaystyle{
 \sum\limits_i {\bf H}_i^2=
 2\Big(2\nu(n-1)+\bnu^2\Big){\bf H}_\tau
 +2\nu^2\sum\limits_{i<j}\Big(\wp(z_i-z_j)+\wp(z_i+z_j)\Big){\rm Id}+
 }
 \\ \ \\
 \displaystyle{
 +\bnu^2\Big(\sum\limits_{i=1}^n\sum\limits_{a=0}^3\bar\nu_a^2\wp(z_i+\Om_a)
 -n\sum\limits_{a=1}^3\bar{\nu'}_a^{\,2}\wp(\Om_a)\Big){\rm Id}\,.
 }
 \end{array}
 \eq
Indeed, the coefficient of each $m_{ij}+m^+_{ij}$ is
$4\nu^2(n-1)+2\nu\bnu^2$, whereas that of each $l_i$ is
$2\nu\bnu(n-1)+\bnu^3$. These are precisely the two coefficients
in $2(2\nu(n-1)+\bnu^2){\bf H}_\tau$.
Substituting (\ref{q610}) into (\ref{q603}) and using
${\bf H}_\tau\psi=-(2\pi\imath/N)\h\p_\tau\psi$ we get
 \beq\label{q611}
 \begin{array}{c}
 \displaystyle{
 \imath\h \kappa\,\p_\tau\psi=\Bigg(
 -\frac{\h^2}{2}\sum\limits_i\p_i^2
 +\nu^2\sum\limits_{i<j}\Big(\wp(z_i-z_j)+\wp(z_i+z_j)\Big)
 -\frac{\h}{2}\sum\limits_i\p_i {\bf H}_i+
 }
 \\ \ \\
 \displaystyle{
 +\frac{\bnu^2}{2}\sum\limits_{i=1}^n\sum\limits_{a=0}^3\bar\nu_a^2\wp(z_i+\Om_a)
 -\frac{n\bnu^2}{2}\sum\limits_{a=1}^3\bar{\nu'}_a^{\,2}\wp(\Om_a)\Bigg)\psi\,.
 }
 \end{array}
 \eq
Under the substitution (\ref{q601}) we have $\bar\mu_a=-\imath\bnu\bar\nu_a$.
By the linearity of (\ref{q720}) in the boundary parameters, (\ref{q604})
gives
 \beq\label{q612}
 \begin{array}{c}
 \displaystyle{
 -\frac{\h}{2}\sum\limits_i\p_i {\bf H}_i=-\imath\h\,\mH(g|\mu)\,.
 }
 \end{array}
 \eq
The remaining terms in (\ref{q611}) reproduce the scalar part
of (\ref{q516}) and the last term in (\ref{q602}).
\end{proof}

For $\nu\neq0$ the spin interaction in (\ref{q612}) is $-\h\nu$
times the spin interaction of the directly quantized Hamiltonian
(\ref{q513}) with bare parameters
 \beq\label{q613}
 \begin{array}{c}
 \displaystyle{
 \frac{\bnu}{\nu}\,(\nu_0,\nu_1,\nu_2,\nu_3)-\frac14\nu^*\,.
 }
 \end{array}
 \eq
The subtraction of $\nu^*/4$ compensates for the interaction with the
reflected copy of the same top in (\ref{q512}).

The last term in (\ref{q602}) depends only on $\tau$. For $\kappa\h\neq0$
it can be removed by the scalar normalization
 \beq\label{q614}
 \begin{array}{c}
 \displaystyle{
 \Psi=\exp\Big(-\frac{\imath n\bnu^2}{2\kappa\h}\int_{\tau_0}^{\tau}
 \sum\limits_{a=1}^3\bar{\nu'}_a^{\,2}
 \wp(\Om_a(t)|t)\,dt\Big)\psi\,,
 \qquad
 \imath\h \kappa\,\p_\tau\Psi=\hat\mH^{\hbox{\tiny{BC-tops}}}(g|\mu)\Psi\,.
 }
 \end{array}
 \eq
%

%%%%%%%%%%%%%%%%%%%%%%%%%%%%%%%%%%%%%%%%%%%%%%%%%%%%%%%%%%%%%%%%%%%%%%%%%%%%%%%%%%%%%%%%%%%%%%%%%
%%%%%%%%%%%%%%%%%%%%%%%%%%%%%%%%%%%%%%%%%%%%%%%%%%%%%%%%%%%%%%%%%%%%%%%%%%%%%%%%%%%%%%%%%%%%%%%%%
\section{Appendix: elliptic functions and elliptic \texorpdfstring{$R$}{R}- and \texorpdfstring{$K$}{K}-matrices}\label{sec7}
\def\theequation{A.\arabic{equation}}
\setcounter{equation}{0}

\paragraph{Elliptic functions.}
Let $\mC/(\mZ+\tau\mZ)$ be an elliptic curve with $\mathop{\rm Im}\tau>0$.
We use the odd Jacobi theta function
 \beq\label{q701}
 \begin{array}{c}
 \displaystyle{
 \vth(z)=\vth(z|\tau)=-\imath\sum\limits_{j\in\mZ}(-1)^j
 \exp\Big(\pi\imath\tau(j+\frac12)^2+2\pi\imath(j+\frac12)z\Big)
 }
 \end{array}
 \eq
and the Kronecker function
 \beq\label{q702}
 \begin{array}{c}
 \displaystyle{
 \phi(z,u)=\frac{\vth'(0)\vth(z+u)}{\vth(z)\vth(u)}=\phi(u,z)\,,\quad
 \phi(z+1,u)=\phi(z,u)\,,\quad \phi(z+\tau,u)=e^{-2\pi\imath u}\phi(z,u)\,.
 }
 \end{array}
 \eq
The first Eisenstein function and the Weierstrass function are given by
 \beq\label{q703}
 \begin{array}{c}
 \displaystyle{
 E_1(z)=\frac{\vth'(z)}{\vth(z)}\,,\qquad
 \wp(z)=-\p_zE_1(z)+\frac{\vth'''(0)}{3\vth'(0)}\,.
 }
 \end{array}
 \eq
In the quasi-classical expansion we use
 \beq\label{q704}
 \begin{array}{c}
 \displaystyle{
 \phi(z,u)=\frac1u+E_1(z)+\frac{u}{2}\Big(E_1^2(z)-\wp(z)\Big)+O(u^2)\,,
 }
 \end{array}
 \eq
 \beq\label{q705}
 \begin{array}{c}
 \displaystyle{
 f(z,u)=\p_u\phi(z,u)=\phi(z,u)\Big(E_1(z+u)-E_1(u)\Big)\,.
 }
 \end{array}
 \eq
The heat equations have the form
 \beq\label{q706}
 \begin{array}{c}
 \displaystyle{
 4\pi\imath\p_\tau\vth(z)=\p_z^2\vth(z)\,,\qquad
 2\pi\imath\p_\tau\phi(z,u)=\p_z\p_u\phi(z,u)\,.
 }
 \end{array}
 \eq

\paragraph{Boundary parameters.}
For the half-periods
 \beq\label{q707}
 \begin{array}{c}
 \displaystyle{
 \Om_0=0\,,\qquad \Om_1=\frac12\,,\qquad
 \Om_2=\frac{1+\tau}{2}\,,\qquad \Om_3=\frac{\tau}{2}
 }
 \end{array}
 \eq
put
 \beq\label{q708}
 \begin{array}{c}
 \displaystyle{
 v(z,u)=\sum\limits_{a=0}^3\nu_a
 \exp(4\pi\imath z\p_\tau\Om_a)\,\phi(2z,u+\Om_a)\,.
 }
 \end{array}
 \eq
The constants in (\ref{q211}) are related to the parameters of $v$ by
 \beq\label{q709}
 \begin{array}{c}
 \displaystyle{
 \left(\begin{array}{c}\bar\nu_0\\ \bar\nu_1\\ \bar\nu_2\\ \bar\nu_3\end{array}\right)
 =\frac12
 \left(\begin{array}{rrrr}
 1&1&1&1\\ 1&1&-1&-1\\ 1&-1&1&-1\\ 1&-1&-1&1
 \end{array}\right)
 \left(\begin{array}{c}\nu_0\\ \nu_1\\ \nu_2\\ \nu_3\end{array}\right)\,.
 }
 \end{array}
 \eq
The same transformation gives $\bar{\nu'}_a$ from the parameters \cite{DZ}
 \beq\label{q710}
 \begin{array}{c}
 \displaystyle{
 \nu'_0=\nu_0\,,\qquad \nu'_1=\nu_1\,,\qquad
 \nu'_2=(-1)^N\nu_2\,,\qquad \nu'_3=\nu_3\,.
 }
 \end{array}
 \eq

\paragraph{Matrix basis.}
Let $Q,\Lambda\in\Mat$ be the matrices with entries
 \beq\label{q711}
 \begin{array}{c}
 \displaystyle{
 Q_{kl}=\delta_{kl}\exp(\frac{2\pi\imath k}{N})\,,\qquad
 \Lambda_{kl}=\delta_{k-l+1=0\,{\rm mod}\,N}\,,\qquad k,l=1,\ldots,N\,.
 }
 \end{array}
 \eq
For $\al=(\al_1,\al_2)\in\mZ^2$ define
 \beq\label{q712}
 \begin{array}{c}
 \displaystyle{
 T_\al=\exp(\frac{\pi\imath\al_1\al_2}{N})Q^{\al_1}\Lambda^{\al_2}\,,\qquad
 \om_\al=\frac{\al_1+\al_2\tau}{N}\,,\qquad
 \vf_\al(z,u)=\exp(\frac{2\pi\imath\al_2 z}{N})\phi(z,u)\,.
 }
 \end{array}
 \eq
The matrices $T_\al$ with $0\leq\al_1,\al_2<N$ form a basis of $\Mat$.
Since $\Lambda Q=\exp(2\pi\imath/N)Q\Lambda$, we have
 \beq\label{q713}
 \begin{array}{c}
 \displaystyle{
 T_\al T_\be=\exp\Big(\frac{\pi\imath}{N}(\al_2\be_1-\al_1\be_2)\Big)T_{\al+\be}\,,
 \qquad T_{(0,0)}=1_N\,.
 }
 \end{array}
 \eq
The factors in (\ref{q713}) cancel in the tensor product, so that
 \beq\label{q714}
 \begin{array}{c}
 \displaystyle{
 [T_\al\otimes T_{-\al},T_\be\otimes T_\be]=0\,.
 }
 \end{array}
 \eq
The involution used in (\ref{q227}) is defined by the matrix \cite{DZ}
 \beq\label{q715}
 \begin{array}{c}
 \displaystyle{
 J=\sum\limits_{k=1}^{N-1}e_{k,N-k}+e_{N,N}
 =\frac{1}{2N}\sum\limits_{\al\in\mZ_{2N}^2}T_\al\,.
 }
 \end{array}
 \eq
Indeed, in the $(k,l)$ entry the sum over $\al_1$ vanishes unless
$2k+\al_2=0$ modulo $2N$. By (\ref{q711}) this gives $l=-k$ modulo $N$.
In particular,
 \beq\label{q716}
 \begin{array}{c}
 \displaystyle{
 J^2=1_N\,,\qquad JT_\al J=T_{-\al}\,.
 }
 \end{array}
 \eq

\paragraph{Quantum $R$- and $K$-matrices.}
In the normalization of (\ref{q210}) the Baxter-Belavin $R$-matrix \cite{BB,LOZ15}
and its conjugate are
 \beq\label{q717}
 \begin{array}{c}
 \displaystyle{
 R^\hbar_{12}(z)=\frac{1}{N}\sum\limits_{\al\in\mZ_N^2}
 \vf_\al(z,\frac{\hbar}{N}+\om_\al)\,T_\al\otimes T_{-\al}\,,
 }
 \end{array}
 \eq
 \beq\label{q718}
 \begin{array}{c}
 \displaystyle{
 \tilde R^\hbar_{12}(z)=J_2 R^\hbar_{12}(z)J_2
 =\frac{1}{N}\sum\limits_{\al\in\mZ_N^2}
 \vf_\al(z,\frac{\hbar}{N}+\om_\al)\,T_\al\otimes T_\al\,.
 }
 \end{array}
 \eq
We use the elliptic $K$-matrix obtained in \cite{MMZ2} by a transformation
of the Komori-Hikami matrix \cite{KH2}. It admits the following two
equivalent representations (used in \cite{MMZ2,DZ})
 \beq\label{q719}
 \begin{array}{c}
 \displaystyle{
 \tilde K^\hbar(z)=\frac{1}{2N}
 \sum\limits_{\be\in\mZ_{2N}\times\mZ_{2N}}
 \exp(\frac{2\pi\imath\be_2 z}{N})\,
 v(z,\frac{\hbar}{N}+\frac{\om_\be}{2})\,T_\be\,,
 }
 \end{array}
 \eq
 \beq\label{q720}
 \begin{array}{c}
 \displaystyle{
 \tilde K^\hbar(z)=\sum\limits_{a=0}^3\nu_a\tilde K^\hbar_a(z)\,,\qquad
 \tilde K^\hbar_a(z)=\frac{1}{2N}
 \sum\limits_{\be\in\mZ_{2N}\times\mZ_{2N}}
 \exp(\frac{2\pi\imath\be_2 z}{N})\,
 \vf_a\Big(2z,\frac{\hbar}{N}+\frac{\om_\be}{2}+\Om_a\Big)T_\be\,.
 }
 \end{array}
 \eq
Here $\vf_a(z,u)=\exp(2\pi\imath z\p_\tau\Om_a)\phi(z,u)$.
In the subscript of $T_{\be-Na}$ we identify $a=0,1,2,3$ with
$(0,0),(1,0),(1,1),(0,1)$, respectively. Replacing $\be$ by $\be-Na$ in
(\ref{q720}) removes $\Om_a$ from the argument of $\phi$ and cancels the
exponential factor in $\vf_a$. The summand is periodic in both indices
with period $2N$ by (\ref{q702}). The pole at $\hbar=0$ now comes from
$\be=0$. Since $T_{-Na}=(-1)^{Na_1a_2}1_N$, its residue is
$\frac12(\nu_0+\nu_1+(-1)^N\nu_2+\nu_3)1_N=\bar{\nu'}_0\,1_N$.

\paragraph{Classical $r$- and $k$-matrices.}
By (\ref{q704}) the first two regular terms in (\ref{q216}) and (\ref{q217}) are
 \beq\label{q721}
 \begin{array}{c}
 \displaystyle{
 r_{12}(z)=\frac{E_1(z)}{N}\,{\rm Id}
 +\frac1N\sum\limits_{\al\in\mZ_N^2\setminus\{0\}}
 \vf_\al(z,\om_\al)\,T_\al\otimes T_{-\al}\,,
 }
 \end{array}
 \eq
 \beq\label{q722}
 \begin{array}{c}
 \displaystyle{
 \tilde r_{12}(z)=\frac{E_1(z)}{N}\,{\rm Id}
 +\frac1N\sum\limits_{\al\in\mZ_N^2\setminus\{0\}}
 \vf_\al(z,\om_\al)\,T_\al\otimes T_\al\,,
 }
 \end{array}
 \eq
 \beq\label{q723}
 \begin{array}{c}
 \displaystyle{
 m_{12}(z)=\frac{E_1^2(z)-\wp(z)}{2N^2}\,{\rm Id}
 +\frac{1}{N^2}\sum\limits_{\al\in\mZ_N^2\setminus\{0\}}
 \exp(\frac{2\pi\imath\al_2 z}{N})\,f(z,\om_\al)\,T_\al\otimes T_{-\al}\,.
 }
 \end{array}
 \eq
Similarly, $\tilde m_{12}(z)=J_2m_{12}(z)J_2$ is obtained by replacing
$T_{-\al}$ with $T_\al$ in the second tensor component of (\ref{q723}).
Using the same shift in (\ref{q720}) and expanding at $\hbar=0$ we get
 \beq\label{q724}
 \begin{array}{c}
 \displaystyle{
 k(z)=\frac{\bar{\nu'}_0}{N}E_1(2z)\,1_N+
 \frac1{2N}\sum\limits_{\substack{\be\in\mZ_{2N}\times\mZ_{2N}\\ \be\neq(0,0)}}
 \exp(\frac{2\pi\imath\be_2 z}{N})\,
 \phi(2z,\frac{\om_\be}{2})\sum\limits_{a=0}^3\nu_a T_{\be-Na}\,,
 }
 \end{array}
 \eq
 \beq\label{q725}
 \begin{array}{c}
 \displaystyle{
 l(z)=\frac{\bar{\nu'}_0}{2N^2}\Big(E_1^2(2z)-\wp(2z)\Big)1_N+
 \frac1{2N^2}\sum\limits_{\substack{\be\in\mZ_{2N}\times\mZ_{2N}\\ \be\neq(0,0)}}
 \exp(\frac{2\pi\imath\be_2 z}{N})\,
 f(2z,\frac{\om_\be}{2})\sum\limits_{a=0}^3\nu_a T_{\be-Na}\,.
 }
 \end{array}
 \eq

\paragraph{The case $N=2$.}
Let $\sigma_1,\sigma_2,\sigma_3$ be the Pauli matrices and
$\sigma_4=\sigma_0=1_2$. With the ordering of half-periods in (\ref{q707})
we have $T_{(1,0)}=-\sigma_3$, $T_{(1,1)}=\sigma_2$, $T_{(0,1)}=\sigma_1$ and $J=1_2$.
Then
 \beq\label{q726}
 \begin{array}{c}
 \displaystyle{
 R_{12}^\hbar(z)=\tilde R_{12}^\hbar(z)
 =\frac12\sum\limits_{a=0}^3\vf_a(z,\Om_a+\frac{\hbar}{2})\,
 \sigma_{4-a}\otimes\sigma_{4-a}\,.
 }
 \end{array}
 \eq
For the boundary matrix we use the parameters
$(\nu^{(2)}_0,\nu^{(2)}_1,\nu^{(2)}_2,\nu^{(2)}_3)
=2(\bar\nu_0,-\bar\nu_1,\bar\nu_2,\bar\nu_3)$.
For the eight-vertex boundary matrices see \cite{VegaXYZ,IK}.
In this basis (\ref{q720}) takes the form
 \beq\label{q727}
 \begin{array}{c}
 \displaystyle{
 \tilde K^\hbar(z)=\frac12\sum\limits_{a=0}^3\nu^{(2)}_a
 \exp(-2\pi\imath\hbar\p_\tau\Om_a)\,
 \vf_a(z-\Om_a,\hbar+\Om_a)\,\sigma_{4-a}=
 }
 \\ \ \\
 \displaystyle{
 =\frac12\sum\limits_{a=0}^3\nu^{(2)}_a
 \exp\Big(2\pi\imath(z+\hbar+\Om_a)\p_\tau\Om_a\Big)
 \phi(z+\Om_a,\hbar+\Om_a)\,\sigma_{4-a}\,.
 }
 \end{array}
 \eq
Using $E_1(z+2\Om_a)=E_1(z)-4\pi\imath\p_\tau\Om_a$ and
$E_1(\Om_a)=-2\pi\imath\p_\tau\Om_a$ for $a\neq0$, we obtain
 \beq\label{q728}
 \begin{array}{c}
 \displaystyle{
 k(z)=\frac{\nu^{(2)}_0}{2}E_1(z)\,\sigma_0
 +\frac12\sum\limits_{a=1}^3\nu^{(2)}_a
 \vf_a(z+\Om_a,\Om_a)\,\sigma_{4-a}\,,
 }
 \end{array}
 \eq
 \beq\label{q729}
 \begin{array}{c}
 \displaystyle{
 l(z)=\frac{\nu^{(2)}_0}{4}\Big(E_1^2(z)-\wp(z)\Big)\sigma_0
 +\frac{E_1(z)}{2}\sum\limits_{a=1}^3\nu^{(2)}_a
 \vf_a(z+\Om_a,\Om_a)\,\sigma_{4-a}\,.
 }
 \end{array}
 \eq
In fact, differentiating the second line of (\ref{q727}) with
respect to $\hbar$ at $\hbar=0$ for $a\neq0$ gives the logarithmic
derivative $2\pi\imath\p_\tau\Om_a+E_1(z+2\Om_a)-E_1(\Om_a)=E_1(z)$.
Thus the traceless part of $l(z)$ is $E_1(z)$ times that of $k(z)$.

%%%%%%%%%%%%%%%%%%%%%%%%%%%%%%%%%%%%%%%%%%%%%%%%%%%%%%%%%%%%%%%%%%%%%%%%%%%%%%%%%%%%%%%%%%%%%%%%%%%%%%%%%%
%%%%%%%%%%%%%%%%%%%%%%%%%%%%%%%%%%%%%%%%%%%%%%%%%%%%%%%%%%%%%%%%%%%%%%%%%%%%%%%%%%%%%%%%%%%%%%
%%%%%%%%%%%%%%%%%%%%%%%%%%%%%%%%%%%%%%%%%%%%%%%%%%%%%%%%%%%%%%%%%%%%%%%%%%%%%%%%%%%%%%%%%%%%%%

\subsection*{Acknowledgments}

This work was supported by the Russian Science Foundation under grant no.\ 25-11-00081
and was carried out at the Steklov Mathematical Institute of the Russian Academy of Sciences.

During the preparation of this work, the authors used ChatGPT for language, grammar and editorial
refinement, typographical and presentational corrections, LaTeX assistance, and supplementary checking
for possible errors and gaps. After using this tool, the authors reviewed and edited the content as needed
and take full responsibility for the content of the published article.

%%%%%%%%%%%%%%%%%%%%%%%%%%%%%%%%%%%%%%%%%%%%%%%%%%%%%%%%%%%%%%%%%%%%%%%%%%%%%%%%%%%%%%%%%%%%%%
%%%%%%%%%%%%%%%%%%%%%%%%%%%%%%%%%%%%%%%%%%%%%%%%%%%%%%%%%%%%%%%%%%%%%%%%%%%%%%%%%%%%%%%%%%%%%%

\begin{small}

\end{small}


\begin{thebibliography}{99}
\setlength{\itemsep}{2pt}
\setlength{\parskip}{1pt}
\addcontentsline{toc}{section}{References}

\bibitem{BB}
R.J. Baxter, {\it Partition function of the eight-vertex lattice model}, Ann. Phys. 70
(1972)
193--228.

\bibitem{Belavin}
A.A. Belavin, {\it Dynamical symmetry of integrable quantum systems}, Nucl. Phys. B 180
(1981)
189--200.

\bibitem{BD}
A.A. Belavin, V.G. Drinfeld, {\it Solutions of the classical Yang--Baxter equation for simple
Lie
algebras}, Funct. Anal. Appl. 16 (1982) 159--180.

\bibitem{Ca}
F. Calogero,
{\it Solution of a three-body problem in one dimension},
J. Math. Phys. 10 (1969) 2191--2196.

F. Calogero,
{\it Solution of the one-dimensional $n$-body problems with quadratic and/or inversely
quadratic pair
potentials},
J. Math. Phys. 12 (1971) 419--436.

B. Sutherland,
{\it Exact results for a quantum many-body problem in one dimension},
Phys. Rev. A 4 (1971) 2019--2021.

B. Sutherland,
{\it Exact results for a quantum many-body problem in one dimension. II},
Phys. Rev. A 5 (1972) 1372--1376.

J. Moser,
{\it Three integrable Hamiltonian systems connected with isospectral deformations},
Adv. Math. 16 (1975) 197--220.

\bibitem{Ch}
O. Chalykh, {\it Quantum Lax pairs via Dunkl and Cherednik operators},
Commun. Math. Phys. 369 (2019) 261--316, arXiv:1804.01766.

\bibitem{ChM}
O. Chalykh, M. Matushko, {\it $R$-matrix Dunkl operators and spin
Calogero-Moser system}, Ann. Henri Poincar\'e (2026),
doi:10.1007/s00023-026-01671-6, arXiv:2509.18989.

\bibitem{VegaXYZ}
H.J. de Vega, A. Gonz\'alez-Ruiz, {\it Boundary K-matrices for the XYZ, XXZ and XXX spin
chains}, J.
Phys. A: Math. Gen. 27 (1994) 6129--6138, arXiv:hep-th/9306089.

\bibitem{DZ}
D. Domanevsky, A. Zotov,
{\it Spin generalizations of the classical elliptic Calogero--Inozemtsev model
and integrable models of interacting tops associated with the ${\rm BC}_n$
root system}, arXiv:2610.37165 [nlin.SI].

\bibitem{Etingof}
P.I. Etingof, {\it Representations of affine Lie algebras, elliptic
$r$-matrix systems, and special functions}, Commun. Math. Phys. 159
(1994) 471--502, arXiv:hep-th/9303018.

\bibitem{FK}
S. Fomin, A.N. Kirillov, {\it Quadratic algebras, Dunkl elements, and Schubert calculus},
in {\it Advances in Geometry}, Progr. Math. 172 (1999) 147--182.

\bibitem{GZZ}
M.D. Gould, Y.-Z. Zhang, S.-Y. Zhao,
{\it Elliptic Gaudin models and elliptic KZ equations},
Nucl. Phys. B 630 (2002) 492--508, arXiv:nlin/0110038.

\bibitem{GrZ18}
A. Grekov, A. Zotov, {\it On R-matrix valued Lax pairs for Calogero--Moser models}, J. Phys. A: Math. Theor. 51 (2018) 315202, arXiv:1801.00245 [math-ph].

\bibitem{GSZ}
A. Grekov, I. Sechin, A. Zotov, {\it Generalized model of interacting integrable tops},
JHEP 10
(2019) 081, arXiv:1905.07820 [math-ph].

\bibitem{Hikami2}
K. Hikami, {\it Gaudin magnet with boundary and generalized
Knizhnik-Zamolodchikov equation}, J. Phys. A: Math. Gen. 28 (1995) 4997--5007.

\bibitem{IK}
T. Inami, H. Konno, {\it Integrable XYZ spin chain with boundaries}, J. Phys. A: Math. Gen.
27 (1994)
L913--L918.

\bibitem{Inoz89}
V.I. Inozemtsev, {\it Lax representation with spectral parameter on a torus for integrable
particle
systems}, Lett. Math. Phys. 17 (1989) 11--17.

\bibitem{Kir}
A.N. Kirillov, {\it On Some Quadratic Algebras I $\frac12$: Combinatorics of Dunkl
and Gaudin
Elements, Schubert, Grothendieck, Fuss-Catalan, Universal Tutte and Reduced Polynomials},
SIGMA 12
(2016), 002, arXiv:1502.00426 [math.RT].

\bibitem{KZ}
V.G. Knizhnik, A.B. Zamolodchikov,
{\it Current algebra and Wess-Zumino model in two dimensions},
Nucl. Phys. B 247 (1984) 83--103.

\bibitem{KH2}
Y. Komori, K. Hikami, {\it Elliptic K-matrix associated with Belavin's symmetric
R-matrix}, Nucl. Phys. B 494 (1997) 687--701.

\bibitem{Korot}
D.A. Korotkin, J.A.H. Samtleben,
{\it On the quantization of isomonodromic deformations on the torus},
Int. J. Mod. Phys. A 12 (1997) 2013--2030, arXiv:hep-th/9511087.

\bibitem{Krich1}
I.M. Krichever, {\it Elliptic solutions of the Kadomtsev--Petviashvili equation and
integrable systems
of particles}, Funct. Anal. Appl. 14 (1980) 282--290.

\bibitem{KT}
G. Kuroki, T. Takebe, {\it Twisted Wess-Zumino-Witten models on elliptic curves},
Commun. Math. Phys. 190 (1997) 1--56, arXiv:q-alg/9612033.

\bibitem{LO2}
A.M. Levin, M.A. Olshanetsky, {\it Painlev\'e-Calogero correspondence},
in {\it Calogero-Moser-Sutherland Models}, CRM Series in Mathematical Physics,
Springer (2000) 313--332, arXiv:alg-geom/9706010.

\bibitem{LOZ14}
A. Levin, M. Olshanetsky, A. Zotov, {\it Planck constant as spectral parameter in
integrable systems
and KZB equations}, JHEP 10 (2014) 109, arXiv:1408.6246 [hep-th].

\bibitem{LOZ15}
A.M. Levin, M.A. Olshanetsky, A.V. Zotov, {\it Quantum Baxter--Belavin R-matrices and
multidimensional Lax pairs for Painlev\'e VI}, Theor. Math. Phys. 184 (2015)
924--939, arXiv:1501.07351 [math-ph].

\bibitem{LOZ161}
A. Levin, M. Olshanetsky, A. Zotov, {\it Noncommutative extensions of elliptic integrable
Euler--Arnold tops and Painlev\'e VI equation}, J. Phys. A: Math. Theor. 49 (2016) 395202, arXiv:1603.06101
[math-ph].

\bibitem{MZ}
M. Matushko, A. Zotov, {\it Anisotropic spin generalization of elliptic
Macdonald--Ruijsenaars
operators and R-matrix identities}, Ann. Henri Poincar\'e, 24 (2023) 3373--3419,
arXiv:2201.05944
[math.QA].

\bibitem{MMZ}
M. Matushko, A. Mostovskii, A. Zotov, {\it R-matrix valued Lax pair for elliptic
Calogero-Inozemtsev
system and associative Yang-Baxter equations of ${\rm BC}_n$ type}, Lett. Math. Phys. 116
(2026) 11, arXiv:2503.22659 [math-ph].

\bibitem{MMZ2}
M. Matushko, A. Mostovskii, A. Zotov, {\it Matrix representations of ${\rm BC}_n$
associative Yang--Baxter equations
and related long-range spin chains}, arXiv:2610.33913 [math-ph].

\bibitem{NY}
H. Nagoya, Y. Yamada, {\it Symmetries of quantum Lax equations for
the Painlev\'e equations}, Ann. Henri Poincar\'e 15 (2014) 313--344,
arXiv:1206.5963.

\bibitem{OP}
M.A. Olshanetsky, A.M. Perelomov, {\it Completely integrable Hamiltonian systems connected
with
semisimple Lie algebras}, Invent. Math. 37 (1976) 93--108.

M.A. Olshanetsky, A.M. Perelomov, {\it Completely integrable classical systems connected
with
semisimple Lie algebras}, Lett. Math. Phys. 1 (1976) 187--193.

M.A. Olshanetsky, A.M. Perelomov, {\it Classical integrable finite-dimensional systems
related to
Lie algebras}, Phys. Rep. 71 (1981) 313--400.

\bibitem{Pol}
A. Polishchuk, {\it Classical Yang--Baxter equation and the $A_\infty$-constraint},
Adv. Math. 168 (2002) 56--95, arXiv:math/0008156 [math.AG].

\bibitem{Polych}
A.P. Polychronakos,
{\it Calogero-Moser models with noncommutative spin interactions},
Phys. Rev. Lett. 89 (2002) 126403, arXiv:hep-th/0112141.

\bibitem{Skl-refl}
E. Sklyanin, {\it Boundary conditions for integrable quantum systems}, J. Phys. A: Math.
Gen. 21
(1988) 2375--2389.

%\bibitem{Stokman}
%J.V. Stokman, {\it Folded and contracted solutions of coupled classical
%dynamical Yang-Baxter and reflection equations}, Indag. Math. 32
%(2021) 1372--1411, arXiv:2104.11144.

\bibitem{Sul} B.I. Suleimanov,
{\it Hamiltonian property of the Painlev\'e equations and the method of isomonodromic deformations},
Differential Equations 30 (1994) 726--732.

\bibitem{Ta}
K. Takasaki, {\it Elliptic Calogero-Moser Systems and Isomonodromic Deformations}, J.
Math. Phys. 40
(1999) 5787--5821, arXiv:math/9905101 [math.QA].

\bibitem{TaRev}
K. Takasaki, {\it Painlev\'e-Calogero correspondence revisited},
J. Math. Phys. 42 (2001) 1443--1473,\\ arXiv:math/0004118.

\bibitem{TaKZ}
K. Takasaki,
{\it Gaudin Model, KZ Equation, and Isomonodromic Problem on Torus},
Lett. Math. Phys. 44 (1998) 143--156, arXiv:hep-th/9711058.

%\bibitem{TLY}
%V. Toledano Laredo, Y. Yang, {\it Universal KZB equations for arbitrary
%root systems}, arXiv:1801.10259 [math.AT].

\bibitem{YSZ}
W.-L. Yang, R. Sasaki, Y.-Z. Zhang, {\it $Z_n$ elliptic Gaudin model
with open boundaries}, JHEP 09 (2004) 046, arXiv:hep-th/0409002.

\bibitem{ZZ}
A. Zabrodin, A. Zotov, {\it Quantum Painlev\'e-Calogero correspondence},
J. Math. Phys. 53 (2012) 073507, arXiv:1107.5672.

A. Zabrodin, A. Zotov, {\it Quantum Painlevé-Calogero correspondence for Painlev\'e VI},
J. Math. Phys. 53 (2012) 073508.

\bibitem{Z04}
A. Zotov, {\it Elliptic linear problem for the Calogero-Inozemtsev model and Painlev\'e VI
equation}, Lett. Math. Phys. 67 (2004) 153--165, arXiv:hep-th/0310260.

\bibitem{Z15} A. Zotov, {\it Higher order analogues of unitarity condition for quantum R-matrices},
Theoret. and Math. Phys. 189:2 (2016) 1554--1562, 	arXiv:1511.02468 [math-ph].

\bibitem{ZL}
A.V. Zotov, A.M. Levin,
{\it Integrable Model of Interacting Elliptic Tops},
Theor. Math. Phys. 146 (2006) 45--52.




\end{thebibliography}
\end{document}